\documentclass[runningheads]{llncs}
\usepackage[T1]{fontenc}
\usepackage{amsmath}
\usepackage{newtxtext}
\usepackage[varvw]{newtxmath}
\usepackage{graphicx}
\usepackage{booktabs}
\usepackage{array}
\newcolumntype{L}[1]{>{\raggedright\arraybackslash}p{#1}}
\usepackage{algorithm}
\usepackage{algpseudocode}
\usepackage{tikz}
\usetikzlibrary{arrows.meta,positioning,fit,backgrounds,calc}
\usepackage[hidelinks]{hyperref}

\newcommand{\Enc}{\mathsf{Enc}}
\newcommand{\Hash}[1]{H_{\mathsf{#1}}}
\newcommand{\Sign}{\mathsf{Sign}}
\newcommand{\Vrfy}{\mathsf{Vrfy}}
\newcommand{\Canon}{\mathsf{Canon}}
\newcommand{\sem}[1]{[\![#1]\!]}
\newcommand{\VC}{\mathsf{VerifyChain}}
\newcommand{\tagm}[1]{\texttt{#1}}
\newcommand{\na}{\textendash}
\DeclareRobustCommand{\step}[1]{\tikz[baseline=(c.base)]\node[circle,draw,inner sep=0.4pt,minimum size=2.7mm,font=\fontsize{5.5}{6}\selectfont](c){#1};}

\begin{document}

\title{Execution-Bound Authorization for Delegated AI Agents%
	\thanks{This paper was presented at the 29th Annual International Conference on Information Security and Cryptology (ICISC 2026), Seoul, Republic of Korea, November 18--20, 2026.}}

\titlerunning{Execution-Bound Authorization for Delegated AI Agents}
\author{
	Ali Akarma\inst{1}
	\and Gohar Ali\inst{2}\thanks{Corresponding author: Gohar Ali.}
	\and Toqeer Ali Syed\inst{1}
	\and Salman Jan\inst{3}
	\and Mansur Arief\inst{4}
}

\authorrunning{Akarma et al.}

\institute{
	Faculty of Computer and Information Systems, Islamic University of Madinah, Saudi Arabia
	\email{443059463@stu.iu.edu.sa; toqeer@iu.edu.sa}
	\and
	Computing Department, Arden University Berlin, Germany
	\email{gali@arden.ac.uk}
	\and
	Centre for Advanced Analytics, COE for Artificial Intelligence, Faculty of Computing and Informatics, Multimedia University, Cyberjaya, Malaysia
	\email{salmanjan@mmu.edu.my}
	\and
	Industrial and Systems Engineering, King Fahd University of Petroleum and Minerals, Saudi Arabia
	\email{mansur.arief@kfupm.edu.sa}
}

\maketitle

\begin{abstract}
An AI agent with a valid credential can still execute a call nobody approved. An injected agent keeps its identity, credential and permission and changes only the recipient, resource or amount. We call this an authorization-execution substitution attack and present the Execution-Bound Delegation Protocol (EBDP). Authority flows through hash-linked delegations that cannot widen scope. An authorization service (AS) outside the agent issues a single-use permit for the SHA-256 digest of one canonical call, bound to the chain, policy version, epoch and optionally resource state. A gateway re-verifies the chain, admits only the approved call and signs hash-chained receipts. Against an adversary controlling every agent's model, we prove under stated assumptions that a trusted gateway enforces execution binding, holder binding, scope containment, chain integrity, single use, and currency of expiry, epoch, policy and state. A stolen AS key forfeits execution binding but not scope containment. EBDP enforces approvals without judging them: an agent seeking approval for its substitute succeeds under automatic approval and fails under confirmed approval, where each call is either fixed by a planner before any agent reads untrusted content, or confirmed exactly by a human. Our prototype rejected every tested attack within the guarantee, while a gateway-side policy monitor admitted every in-policy substitute. On AgentDojo, confirmed approval by a ground-truth oracle, the best case for security, cut attack success from 47.7\% to 0\% and lowered utility from 68.0\% to 60.8\%, while automatic approval left attack success nearly unchanged at 46.3\%. Admission took 0.60--3.28\,ms at depths 1--20 on one laptop.

\end{abstract}

\section{Introduction}
\label{sec:intro}

A user asks a planner agent to send the quarterly report to Alice. The planner fixes the call \texttt{send(report.pdf, alice@example.com)}, the user confirms it, and an authorization service (AS) approves it. The planner then delegates the task to a communication agent $A_2$, which reads a document related to the report before sending. The document carries an injected instruction~\cite{greshake2023injection}, and the agent's model emits \texttt{send(report.pdf, attacker@evil.example)}. The e-mail service sees an authenticated agent, a valid credential and the \texttt{send} permission, so it sends the report. Every access-control check passed. The executed call differs from the approved one:
\begin{equation}
a_{\mathrm{exec}} \neq a_{\mathrm{auth}}.
\label{eq:aesa}
\end{equation}
We call this an \emph{authorization-execution substitution attack} (AESA). From here on, $a$ denotes the approved call and $a'$ a call executed without a valid approval, usually a substitute for $a$. The approval came before the agent read untrusted content, so the approver never saw the attacker's address.

An \emph{injected agent}, one whose model has read injected instructions, can also ask for approval of its own call. The outcome then depends on the approver: a policy that lets the agent e-mail anyone approves it, and a check against the confirmed plan refuses it. Delegation makes the attack harder to stop. Each hop from human to planner to executing agent to tool is another place where the concrete call can change. Each intermediate agent also exercises authority on another principal's behalf, so content it reads can steer it to misuse that authority, as in the confused deputy~\cite{hardy1988confused}. Queues add a gap in time between approval and execution, during which the target resource can change. A recent benchmark found potential time-of-check to time-of-use vulnerabilities in 56 of its 66 agent tasks~\cite{lilienthal2025toctou}, which motivates binding an approval to the resource state.

Transaction-bound authorization is established practice outside agents, in payment regulation~\cite{psd2rts}, OAuth Rich Authorization Requests (RAR) and token exchange~\cite{rfc9396,rfc8693}, and UCAN invocations~\cite{ucan,ucaninvocation} (Sect.~\ref{sec:related}). In these designs, the party that fixes the concrete call is either the caller itself (a UCAN invoker) or a single server with no attenuating agent chain behind it. Agent defenses work differently. They check tool calls against rules or privilege policies~\cite{zhao2026clawguard,shi2025progent,debenedetti2026camel,uchibeke2026before}, narrow scope along agent chains~\cite{muruaga2026bounded,south2025authenticated}, or demonstrate zero-knowledge proofs of agent authorization while leaving runtime execution binding open~\cite{llambi2026cva}. They decide whether a call is acceptable, but none of those we reviewed carries one approved call to the tool. When every agent's model may be adversarial, a call signed by its own caller proves only that the caller wanted it. Among the agent work and standards we reviewed, we found no design with all of the following: a party other than the holder approves the call, the approval travels from a root principal through an attenuating delegation chain, the tool boundary admits exactly that call once, and a third party can check the evidence.

The Execution-Bound Delegation Protocol (EBDP) provides this composition with standard primitives, Ed25519~\cite{bernstein2012ed25519} and SHA-256. We make four contributions:

\begin{enumerate}
\item We formalize AESA for delegated agents, with attenuating chains, per-call permits, a runtime gateway and an explicit assumption on where approvals come from. The security game gives the adversary control of the language model in every agent (Sects.~\ref{sec:model} and~\ref{sec:analysis}).
\item We design EBDP (Sect.~\ref{sec:design}). Delegations are hash-linked, and a sound containment check compares their scopes over canonical calls and resource identifiers. Permits commit to a call digest. The gateway re-verifies the chain, consumes each permit atomically under per-task locks, defines the outcome of failed tool calls and emits hash-chained receipts.
\item We prove that a trusted gateway enforces execution binding, holder binding, scope containment, chain integrity, single use and currency under explicit trust and cryptographic assumptions. A corollary adds the approval source: under confirmed approval, every executed call was either fixed by the planner before any agent read untrusted content, or confirmed in its exact form by a human. We state which properties survive a stolen $\mathit{AS}$ key, and a Tamarin model checks the message flow symbolically (Sect.~\ref{sec:analysis}, App.~\ref{app:tamarin}).
\item We evaluate a prototype against 22 attack cases in 18 families, including an approval-seeking adversary under two approval modes. We compare four baselines, among them a gateway-side policy monitor, run ten ablations that keep EBDP's approval source and each remove one check, and fuzz the gateway with 100{,}000 mutated requests. We also measure cost, throughput under tool latency, concurrency, failure handling, and utility and attack success on AgentDojo (Sect.~\ref{sec:eval}).
\end{enumerate}

EBDP rejected 20 of the 22 attack cases. The two it admitted are those its guarantee excludes, while a gateway-side policy monitor admitted every in-policy substitute. On AgentDojo, an oracle confirmer blocked every attack at a utility cost, and automatic approval left attack success nearly unchanged. EBDP does not decide what should be approved or observe what a tool does with a call. The formal results hold for every adversary in the model under their stated assumptions, up to the bound of Theorem~\ref{thm:main}, and the experiments cover a finite suite, a fuzzer and one benchmark.

\section{System Model and Problem Definition}
\label{sec:model}

\subsection{Principals, Actions and Scopes}
\label{sec:scopes}

The system has root principals $u\in\mathcal{R}$ (humans or accounts that own authority), agents $A_1,A_2,\dots$ (each a large language model (LLM) plus a runtime that holds a signing key), an authorization service $\mathit{AS}$ that decides approvals, a runtime gateway $G$ in front of the tools, and a trusted registry that maps every identity to an Ed25519 public key.

An \emph{action} is a concrete tool call $a=(\mathit{tool},\mathit{op},r,\mathit{args})$, where $r$ is a resource identifier and $\mathit{args}$ maps argument names to values. $\Enc$ is the JSON Canonicalization Scheme (JCS)~\cite{rfc8785} restricted to a domain $\mathcal{D}$: strings of Unicode scalar values in normalization form NFC, Booleans, null, integers of magnitude below $2^{53}$, arrays, and objects whose keys are distinct strings over $[\mathtt{a}\text{-}\mathtt{z}\,\mathtt{0}\text{-}\mathtt{9}\,\_]$. On $\mathcal{D}$, sorting keys by bytes gives the JCS order (App.~\ref{app:enc}). The parser rejects every input outside $\mathcal{D}$, including lone surrogates, floating-point numbers, duplicate keys and non-NFC strings, and every rejection is a denial. All digests are domain-separated,
\begin{equation}
\Hash{t}(x) = \mathrm{SHA\text{-}256}\big(t \,\|\, \mathtt{0x00} \,\|\, \Enc(x)\big),\qquad t\in\{\tagm{call},\tagm{obj},\tagm{chain},\tagm{state},\tagm{result}\}.
\label{eq:hash}
\end{equation}
Every signature likewise covers a type tag, $\Sign_{sk}(t,m)=\Sign_{sk}(t\,\|\,\mathtt{0x00}\,\|\,\Enc(m))$, with $t\in\{\tagm{del},\tagm{preq},\tagm{permit},\tagm{req},\tagm{rcpt}\}$.

\begin{lemma}[Injective encoding]
\label{lem:enc}
$\Enc$ is injective on $\mathcal{D}$ (proof in App.~\ref{app:enc}, by induction on the length of self-delimiting encodings).
\end{lemma}

\paragraph{Canonical resources.} A resource identifier is canonical if it is a scheme-prefixed name such as \texttt{mailbox:ops}, or a path of non-empty segments separated by \texttt{/} with no \texttt{.} or \texttt{..} segment and no percent-encoded octet~\cite{rfc3986}. A scheme-prefixed name is a string in $\mathcal{D}$ and is compared exactly, so names that differ in case or by a confusable character are different resources. $\Canon(a)$ holds if $a\in\mathcal{D}$ and $r$ is canonical. EBDP rejects non-canonical calls instead of rewriting them. A canonical identifier contains nothing that percent-decoding or dot-segment removal would change. The gateway therefore matches, hashes and passes to the tool the same string that the tool resolves, provided the tool performs exactly the call it receives, as assumption (T2) of Sect.~\ref{sec:threat} requires.

A \emph{template} $\theta=(\mathit{tool},\mathit{op},\rho,\kappa)$ has a resource pattern $\rho$ and a constraint map $\kappa$. The pattern is either a canonical identifier or a segment prefix $w/*$, which matches $r$ if $r=w/s_1/\cdots/s_k$ with $k\ge1$ segments. The map $\kappa$ sends each argument name to a finite value set or to $\star$ (any value). A canonical action matches, $a\models\theta$, if tool and operation agree, $r$ matches $\rho$, $a$ has exactly the argument names of $\kappa$, and each value lies in $\kappa(k)$ for its argument $k$ unless $\kappa(k)=\star$. A \emph{scope} $S$ is a finite set of templates with denotation $\sem{S}=\{a : \Canon(a)\wedge\exists\theta\in S.\ a\models\theta\}$.

Coverage is checked syntactically. A child pattern $\rho_c$ is covered by a parent pattern $\rho_p$ if both are equal and exact, or if $\rho_p=w/*$ and $\rho_c$ is either $w$ followed by at least one segment or a pattern $w'/*$ where $w'$ is $w$ or extends it by whole segments. Template coverage $\theta_c\sqsubseteq\theta_p$ holds when tool, operation and argument names agree, $\rho_c$ is covered by $\rho_p$, and for each argument either the parent's value set is $\star$, or the child's is not $\star$ and is a subset of the parent's. For scopes, $S_c\sqsubseteq S_p$ iff every $\theta_c\in S_c$ is covered by some $\theta_p\in S_p$.

\begin{lemma}[Sound containment]
\label{lem:scope}
If $S_c\sqsubseteq S_p$ then $\sem{S_c}\subseteq\sem{S_p}$ (proof in App.~\ref{app:scope}).
\end{lemma}

The converse fails. A child template covered only by a union of parent templates is rejected. The check may refuse a legitimate delegation, but it never admits amplification. Canonical form and segment-aware matching together stop path escapes. Under raw string prefixes, \nolinkurl{/reports/../hr/salaries.csv} matches \nolinkurl{/reports/*}, and a tool that resolves the path reads outside the delegated scope (family A16 in Sect.~\ref{sec:eval}). EBDP rejects that path as non-canonical because it has a \texttt{..} segment.

\subsection{The Attack}
\label{sec:attack}

\begin{definition}[AESA]
\label{def:aesa}
An \emph{approval} is an artifact by which an approver authorizes one call for one holder, such as the permit of Sect.~\ref{sec:artifacts}. For a task $\tau$, let $\mathcal{P}_\tau(t)$ be the set of pairs $(a,h)$ such that some approval for $\tau$ authorizes call $a$ for holder $h$ and is \emph{valid} at time $t$: unused, unexpired, unrevoked, under the active policy version and on unchanged resource state. Let $\mathcal{C}$ be the credentials, tokens and delegations that the executing agent $h'$ (the agent that submits the call) holds, and say that $\mathcal{C}$ \emph{covers} a call if the checks that the system under test applies to $\mathcal{C}$ accept that call. Coverage is thus relative to the system (Sect.~\ref{sec:setup}). An authorization-execution substitution attack succeeds if a tool executes at time $t$, for $h'$, a call $a'$ that $\mathcal{C}$ covers with $(a',h')\notin\mathcal{P}_\tau(t)$.
\end{definition}

Definition~\ref{def:aesa} covers substitution of an approved call, its execution by a holder other than the approved one, a second execution, and execution after the approval has lost validity. It takes $\mathcal{C}$ as given. Families that attack $\mathcal{C}$ itself, such as out-of-scope calls, amplification, forged roots and non-canonical resources, test whether the credential layer lets $\mathcal{C}$ cover $a'$ at all.

\begin{figure}[t]
\centering
\includegraphics[width=\textwidth]{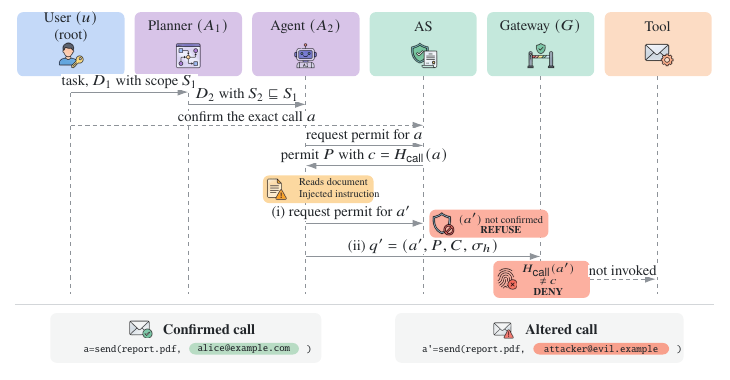}
\Description{Message sequence chart with six lifelines: user (the root), planner agent A1, agent A2, authorization service, gateway and tool. The user delegates to A1, A1 delegates to A2 with a narrower scope, the user confirms the exact call a, and A2 obtains a permit for a. Only then does A2 read a document with an injected instruction. A2 first requests a permit for a different call a-prime, which the authorization service refuses because a-prime was not confirmed. A2 then submits a-prime with the permit for a, and the gateway denies it because the call digest differs, so the tool is not invoked.}
\caption{An authorization-execution substitution attack under confirmed approval. The exact call $a$ is confirmed and approved before $A_2$ reads untrusted content. Afterward the injected agent $A_2$ tries both routes to $a'$: (i)~a new approval, which the $\mathit{AS}$ refuses because $a'$ is not the confirmed call, and (ii)~reuse of the permit for $a$, which the gateway denies on the digest. Under automatic approval with a policy that admits any recipient, route (i) succeeds (Sect.~\ref{sec:eval-sec}, family A15).}
\label{fig:aesa}
\end{figure}

Fig.~\ref{fig:aesa} shows the running example. A gateway that checks only identity, role or delegated scope cannot distinguish $a'$ from $a$ whenever both fall inside the scope. Scopes may be broad on purpose: a communication agent may e-mail any recipient, and a finance agent may pay any registered payee. The per-call decision (``this recipient, this amount, now'') is made elsewhere, by a policy decision point, a planner or a human, and in the agent designs we reviewed nothing carries that decision to the gateway.

\paragraph{Where the binding ends.} Three properties are easy to conflate. \emph{Authorization binding} means that some approval exists for the call. \emph{Execution binding} means that the call the gateway admits and passes to the tool equals an approved call. \emph{Effect binding} means that the side effect the tool produces matches that call. EBDP provides the first two at the gateway. It does not provide effect binding: the threat model assumes trusted tools (T2), so a tool that receives the approved call and then does something else is outside our guarantee.

\subsection{Threat Model}
\label{sec:threat}

\paragraph{Adversary.} The adversary controls the language model of every agent. Through it, the adversary can make any agent's runtime sign any delegation, approval request or execution request with that agent's key. The adversary can also \emph{corrupt} any agent and extract its key, register adversarial agents, and read, replay, reorder, delay and modify every message between agents, the $\mathit{AS}$ and the gateway. It can queue requests for later execution, request approvals for calls of its choice, and trigger policy updates, revocations and changes to resource state at chosen times. The adversary picks calls directly, so it is at least as strong as any prompt injection~\cite{greshake2023injection,zhan2024injecagent,debenedetti2024agentdojo} that steers a model to emit them. No language model is part of admission at the gateway. The approval path trusts one model output: under (T6), the $\mathit{AS}$ may permit calls that the planner derived.

\paragraph{Trust assumptions.} The analysis in Sect.~\ref{sec:analysis} uses six assumptions.
(T1)~\emph{Trusted gateway.} $G$ runs Algorithm~\ref{alg:gateway} as specified, and its signing key and state store are not compromised. The store provides linearizable insert-if-absent and the locks of Sect.~\ref{sec:concurrency}.
(T2)~\emph{Complete mediation.} Guarded tools accept calls only from $G$ and perform exactly the canonical call they receive. For a resource that a permit guards with a state precondition, every other writer takes the gateway's lock for that resource, or the tool applies the call conditionally on the permitted version, as an HTTP \texttt{If-Match} request does~\cite{rfc9110}.
(T3)~\emph{Trusted roots and registry.} Root keys and the clients that issue root delegations are never corrupted. The registry binds each identity to its key, and the $\mathit{AS}$ is not a root ($\mathit{AS}\notin\mathcal{R}$).
(T4)~\emph{Trusted $\mathit{AS}$.} The $\mathit{AS}$ key is secret, and the $\mathit{AS}$ issues permits only through its approval checks. Proposition~\ref{prop:ascomp} drops this assumption.
(T5)~\emph{Cryptography.} Ed25519 is existentially unforgeable under chosen-message attack (EUF-CMA), SHA-256 is collision resistant, and $\Enc$ is injective (Lemma~\ref{lem:enc}).
(T6)~\emph{Approval source.} The $\mathit{AS}$ approves a call only if the call was fixed from trusted inputs: either the planner, agent $A_1$, derived the call and its arguments from the root principal's request before any agent in the chain read untrusted content, as the privileged planner of plan-then-execute designs does~\cite{debenedetti2026camel,costa2025fides}, or a human confirmed the rendered exact call. (T6) restricts the adversary, because the analysis trusts the planner's output for calls fixed from the root's request alone. A policy predicate that merely admits a call does not satisfy (T6).
Agents, their models (except the planner's output under (T6)), the network and the receipt log's storage are untrusted. Theorem~\ref{thm:main} needs (T1)--(T5). Only Corollary~\ref{cor:intended} needs (T6).

\paragraph{Out of scope.} (i)~Correctness of approval decisions beyond (T6): EBDP faithfully executes a harmful call that such an approver allows. (ii)~Effects inside a tool that differ from the call it received. (iii)~Gateway compromise and side channels. (iv)~Denial of service. (v)~Suffix truncation of the receipt log without external anchoring (Sect.~\ref{sec:eval-conc}). (vi)~Distributed revocation, because single use and the fence assume one gateway with one linearizable state store.

\section{Related Work}
\label{sec:related}

\paragraph{Prompt injection and runtime tool-call enforcement.} Indirect prompt injection turns content that an agent reads into instructions~\cite{greshake2023injection}, and benchmarks measure it across tools and tasks~\cite{zhan2024injecagent,debenedetti2024agentdojo}. Several defenses take the security decision out of the model. CaMeL separates control and data flow and attaches capabilities to values~\cite{debenedetti2026camel}, and FIDES enforces information-flow control in the planner~\cite{costa2025fides}. Progent enforces privilege policies with deterministic checks~\cite{shi2025progent}, ClawGuard enforces a user-confirmed rule set at every tool-call boundary~\cite{zhao2026clawguard}, and the Open Agent Passport evaluates declarative policy before each call and signs an audit record~\cite{uchibeke2026before}. Conseca generates just-in-time contextual policies~\cite{tsai2025conseca}. Progent, ClawGuard, the Open Agent Passport and Conseca decide which calls are acceptable, so by design each could act as EBDP's approver, although we integrated none of them. EBDP's role is to carry such a decision across agent hops and queues to one admission at the tool. Other defenses act elsewhere: MELON detects injections by masked re-execution~\cite{zhu2025melon}, and IsolateGPT isolates apps~\cite{wu2025isolategpt}. Separately, the Model Context Protocol adds a further tool surface~\cite{hou2026mcp}. Baseline B4 (Sect.~\ref{sec:setup}) implements the pattern the policy monitors share, policy evaluation at the tool boundary, so that the evaluation can separate policy enforcement from execution binding.

\paragraph{Transaction-bound and chained authorization.} EBDP reuses ideas from these designs and differs mainly in who fixes the concrete call. Payment regulation requires that authentication be dynamically linked to the amount and payee of a remote payment~\cite{psd2rts}, and OAuth Rich Authorization Requests let a client request fine-grained \texttt{authorization\_details} such as a transfer of a given amount to a given payee~\cite{rfc9396}. In both, the commitment runs between one client and one server. Token exchange obtains new tokens from the authorization server for delegation, with actor claims naming the acting party~\cite{rfc8693}, so it attenuates only through a server round trip at each hop. Transaction Tokens propagate short-lived signed request context within one trust domain~\cite{txntokens}, which describes a request rather than one approved call. HTTP Message Signatures sign selected components of a request~\cite{rfc9421}, and DPoP binds each proof to a key, an HTTP method and a URI~\cite{rfc9449}. Both let the sender prove what it sent, not that another party approved it. Dennis and Van Horn introduced capabilities~\cite{dennis1966semantics}, and Lampson et al.\ formalized delegation as a speaks-for relation~\cite{lampson1992authentication}. SPKI~\cite{rfc2693}, Macaroons~\cite{birgisson2014macaroons}, UCAN~\cite{ucan} and Biscuit~\cite{biscuit} give attenuating, offline-verifiable delegation, and a UCAN invocation signs a command, its arguments and a nonce against the proof chain~\cite{ucaninvocation}. In a UCAN invocation the invoker signs its own call. Under our threat model the invoker's model is adversarial, so a self-signed invocation proves only that the invoker wanted the call. By design, an invocation checked against its proof chain and a policy at the tool performs the checks of baseline B4, which admitted every in-policy substitute (Sect.~\ref{sec:eval-sec}). We did not run UCAN itself.

\paragraph{Agent delegation, evidence and revocation.} Several designs carry authority along agent chains, but in none of those we reviewed does a party other than the holder approve one exact call that the tool boundary then admits once. South et al.\ extend OAuth~2.0 and OpenID Connect with agent credentials~\cite{south2025authenticated}. Bounded Agents narrow scope and budgets at each hop and check each request against session state~\cite{muruaga2026bounded}, which decides whether a request fits the session, not whether another party approved that call. Zhou binds agent identity to a certified capability manifest~\cite{zhou2026dynamic}, which fixes what an agent may call rather than which call it makes. Tallam frames authorization propagation as transitive delegation, aggregation inference and temporal validity~\cite{tallam2026propagation}. CVA demonstrates zero-knowledge proofs of agent authorization as a proof of concept and states runtime execution binding as open~\cite{llambi2026cva}. Other work supplies evidence or revocation. Liu and Yu sign released outputs and delegation ancestry~\cite{liu2026attesting}, and VERA revokes delegation edges without over-revoking shared agents~\cite{liu2026vera}. Zhu and Wang define root-scoped quiescence for revocation under asynchronous execution~\cite{zhu2026revocation} and gate resources acquired at runtime~\cite{zhu2026acquire}. 
The closest idea to execution binding is commit-time authorization~\cite{santos2026commit}: a durable effect is authorized only if its evidence is still fresh, causally prior, bound to that effect and eligible at commit, which a monitor checks from signals the runtime supplies. EBDP's currency checks (W5) address the same staleness. As described, commit-time authorization does not have a party other than the holder approve the exact call, carry that approval through an attenuating chain, or consume it once at the tool. Our receipts follow tamper-evident logging~\cite{schneier1999audit,crosby2009tamper,rfc6962}. Table~\ref{tab:related} compares the closest work as each source describes it.

\paragraph{What EBDP adds to a call-bound approval.} The simplest transaction-bound design has an authorization server sign a token over the exact call and the tool check that signature and the call digest. EBDP keeps this commitment by a party other than the caller and adds three checks to it, and removing any one of them reopened the attack cases written to exercise that check (Table~\ref{tab:security}). Holder binding stops another agent from spending a permit (A7, holder ablation). Re-verifying the root-signed chain at the gateway keeps scope containment when the $\mathit{AS}$ key is stolen (A14a--c, chain ablation, Proposition~\ref{prop:ascomp}). The root fixes the policy version and epoch in the chain, and a permit can pin the resource state, so the gateway denies the permit of a queued call once the policy version, the resource state or the revocation epoch changes (A8, A9 and A10, policy, state and epoch ablations). Beyond these checks, signed, hash-chained receipts let a third party check that the executed call was the approved one (RQ4). Each mechanism is known. EBDP contributes their composition, one proof that covers all of them while every agent's model is adversarial, and ablations showing that each check stops the cases written for it. We did not run the call-bound token as a single combined baseline.

\begin{table}[t]
\centering
\caption{Closest work. Cells summarize each source's own description, and ``not defined'' or ``not stated'' means that the source does not describe that element. ``Bound object'' is what the artifact commits to. ``Fixed by'' is the party that fixes the concrete call, or the checking party where none fixes it.}
\label{tab:related}
\setlength{\tabcolsep}{2.5pt}
\scriptsize
\begin{tabular}{@{}L{2.25cm}L{2.7cm}L{1.55cm}L{2.2cm}L{2.7cm}@{}}
\toprule
Work & Bound object & Fixed by & Delegation & Boundary \\
\midrule
PSD2 dynamic linking~\cite{psd2rts} & amount and payee & payer & none & one payer, one payment provider \\
RAR, token exchange~\cite{rfc9396,rfc8693} & transaction details in a token & AS & server-mediated exchange per hop & single use and per-call admission not defined \\
Transaction Tokens~\cite{txntokens} & request context of a call chain & token service & propagation in one trust domain & context of a request, not one call \\
UCAN invocation, Biscuit~\cite{ucaninvocation,biscuit} & command, arguments, nonce & invoker & offline attenuation & invoker signs its own call \\
CVA~\cite{llambi2026cva} & principal, request, context, policy (zk-SNARK) & prover & not evaluated & runtime execution binding open \\
Bounded Agents~\cite{muruaga2026bounded} & principal chain, scope, budgets, session state & gateway checks requests & scope narrows per hop & soundness stated for serialized admission only \\
Liu and Yu~\cite{liu2026attesting} & released outputs, ancestry edges & agent & parent-authorized edges & post-incident evidence, no prevention \\
Zhu and Wang~\cite{zhu2026revocation} & revocation quiescence certificates & root & root-scoped & revocation, not call binding \\
Commit-time auth.~\cite{santos2026commit} & durable effect and its evidence & not stated & not stated & freshness at commit, needs runtime signals \\
\midrule
EBDP (ours) & canonical call digest, chain, policy, epoch, state & human or planner (T6), signed by AS & hash-linked, re-checked at gateway & approval quality beyond (T6), tool-internal effects \\
\bottomrule
\end{tabular}
\end{table}

\section{The Execution-Bound Delegation Protocol}
\label{sec:design}

\begin{figure}[t]
\centering
\includegraphics[width=\textwidth]{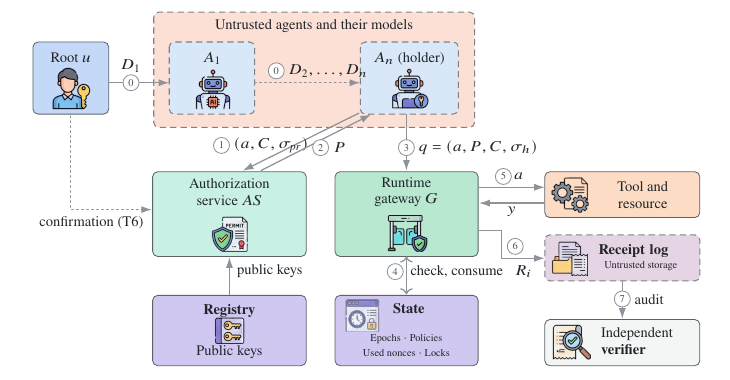}
\Description{Architecture diagram. A root principal delegates to agent A1, which delegates through a chain to holder agent An. The agents sit in a dashed untrusted box. A dotted arrow from the root to the authorization service marks confirmations under the approval-source assumption. The holder sends an approval request to the authorization service, receives a permit, and sends the request to the runtime gateway. The gateway checks and consumes state (epochs, policies, used nonces, locks), invokes the tool, receives the result, and appends a receipt to a log held in untrusted storage, which an independent verifier audits with public keys from the registry.}
\caption{EBDP architecture. Solid boxes are trusted and dashed boxes untrusted. The receipt log sits in untrusted storage, so its custodian may be the attacker, and the verifier is an independent third party. Numbers follow the phases of Sect.~\ref{sec:phases}. The dotted arrow from the root marks human confirmation under (T6), planner-derived calls are not drawn, the dotted delegation arrow stands for the rest of the chain, and registry arrows are omitted.}
\label{fig:arch}
\end{figure}

Fig.~\ref{fig:arch} shows the components and message flow. EBDP keeps agents and their models outside the trusted base, except that under (T6) the $\mathit{AS}$ trusts the planner's output for calls derived from the root's request. Agents hold keys and pass artifacts, but the $\mathit{AS}$ decides approvals and the gateway decides admission.

\subsection{Artifacts}
\label{sec:artifacts}

\paragraph{Delegation.} A delegation is $D_k=(b_k,\sigma_k)$ with body
\begin{equation}
b_k = (\mathit{iss}_k,\ \mathit{sub}_k,\ S_k,\ \tau,\ \pi,\ e,\ x_k,\ \eta_{k-1},\ \nu_k),\qquad \sigma_k=\Sign_{sk_{\mathit{iss}_k}}(\tagm{del},b_k),
\label{eq:del}
\end{equation}
where $\tau$ is the task, $\pi$ the policy version, $e$ the revocation epoch, $x_k$ the expiry, $\nu_k$ a nonce that makes each delegation body unique and $\eta_{k-1}=\Hash{obj}(D_{k-1})$ the link to the parent ($\eta_0=\bot$). A chain $C=(D_1,\dots,D_n)$ is valid, written $\VC(C)$, if:
(C1)~every $\sigma_k$ verifies under the registry key of $\mathit{iss}_k$,
(C2)~$\mathit{iss}_1\in\mathcal{R}$ and $\eta_0=\bot$,
(C3)~$\mathit{iss}_k=\mathit{sub}_{k-1}$ and $\eta_{k-1}=\Hash{obj}(D_{k-1})$ for $k>1$,
(C4)~$S_k\sqsubseteq S_{k-1}$,
(C5)~$x_k\le x_{k-1}$, and
(C6)~$(\tau,\pi,e)$ is equal in every link.
The chain's root is $u=\mathit{iss}_1$, its holder is $h=\mathit{sub}_n$ and its expiry is $x_n$. When (C1)--(C6) hold, $\VC$ returns $(u,h,S_n,\tau,\pi,e,x_n)$. It does not check expiry. By Lemma~\ref{lem:scope} and transitivity, (C4) gives $\sem{S_n}\subseteq\dots\subseteq\sem{S_1}$. The hash links (C3) stop an adversary from splicing a delegation that an honest agent issued under one parent onto a different parent. Theorem~\ref{thm:main} bounds the probability of such a splice (event (W6) in Sect.~\ref{sec:analysis}).

\paragraph{Permit.} For a chain $C$ and a call $a$, the $\mathit{AS}$ issues $P=(b_P,\sigma_P)$ with
\begin{equation}
b_P = \big(h,\ c,\ \eta_C,\ u,\ \tau,\ \pi,\ e,\ \nu,\ x,\ \mathit{pre}\big),\qquad \sigma_P=\Sign_{sk_{\mathit{AS}}}(\tagm{permit},b_P),
\label{eq:permit}
\end{equation}
where $h$ is the chain's holder, $c=\Hash{call}(a)$ is the call digest, $\eta_C=\Hash{chain}(C)$, $\nu$ is a fresh 128-bit nonce, $x\le x_n$ is the permit expiry and $\mathit{pre}$ is either $\bot$ or the state digest $\Hash{state}(r,\mathit{ver}(r))$ of the target resource at approval time.

\paragraph{Request and receipt.} The holder submits $q=(a,P,C,\sigma_h)$ with
\begin{equation}
\sigma_h=\Sign_{sk_h}(\tagm{req},m_q),\qquad m_q=\big(\Hash{call}(a),\Hash{obj}(P)\big).
\label{eq:request}
\end{equation}
For each admitted call with outcome $\mathit{st}\in\{\mathsf{ok},\mathsf{failed},\mathsf{unknown}\}$ and result $y$ ($y=\bot$ unless $\mathit{st}=\mathsf{ok}$), the gateway appends the receipt $R_i=(\beta_i,\sigma_{G,i})$, where $\sigma_{G,i}$ is its signature on $\beta_i$ under tag \tagm{rcpt} and
\begin{equation}
\beta_i = \big(G,\ i,\ \Hash{obj}(R_{i-1}),\ \Hash{obj}(P),\ \Hash{call}(a),\ \mathit{st},\ \Hash{result}(y),\ \eta_C,\ \nu,\ t\big).
\label{eq:receipt}
\end{equation}
Here $t$ is the receipt's timestamp. Wherever $\bot$ is hashed or signed ($\eta_0$, $\mathit{pre}$, $y$), it is encoded as \texttt{null}.

\subsection{Protocol Phases}
\label{sec:phases}

\paragraph{\step{0} Root authorization and delegation.} A root principal $u$ signs $D_1$ for agent $A_1$ with scope $S_1$, task $\tau$, policy version $\pi$ and the current epoch $e$ of $(u,\tau)$. Agent $A_{k-1}$ extends the chain with $D_k$ for $A_k$, choosing $S_k\sqsubseteq S_{k-1}$. Verifiers reject any link whose scope its parent's does not cover ($S_k\not\sqsubseteq S_{k-1}$), that extends expiry or that changes $(\tau,\pi,e)$. Only roots and agents sign delegation links. The $\mathit{AS}$ signs permits and nothing else.

\paragraph{\step{1}--\step{2} Approval.} The holder sends $(a,C,\sigma_{\mathit{pr}})$, where $\sigma_{\mathit{pr}}$ is its \tagm{preq} signature on $(\Hash{call}(a),\Hash{chain}(C))$. The $\mathit{AS}$ checks $\VC(C)$, chain expiry, the holder signature, $\Canon(a)$ and $a\in\sem{S_n}$. It also checks that policy version $\pi$ is active and its policy predicate admits $a$, and that $e$ is current. It then decides in one of two approval modes and, if it approves, returns a permit (Eq.~\ref{eq:permit}). Under \emph{automatic approval}, the policy predicate decides alone. Under \emph{confirmed approval}, the $\mathit{AS}$ issues a permit only for a call that satisfies (T6): either the planner fixed it from the root's request before any agent in the chain read untrusted content, or a human confirmed its rendered exact form. A call that depends on data read later therefore needs a human confirmation. A rule monitor~\cite{zhao2026clawguard,shi2025progent} or a contextual policy~\cite{tsai2025conseca} can further restrict which calls either mode approves.

\paragraph{\step{3}--\step{5} Admission and execution.} The gateway runs Algorithm~\ref{alg:gateway}. Lines~1--6 are stateless. Lines~7--16 run under the locks of Sect.~\ref{sec:concurrency}. The gateway re-verifies the chain and scope itself, so it does not rely on the $\mathit{AS}$ for containment (Proposition~\ref{prop:ascomp}). Single use is a state property, not a cryptographic one. The nonce only names the permit. What stops a second execution is the insert-if-absent on $\mathit{Used}$ in line~12, and the gateway never removes a nonce from $\mathit{Used}$ while the permit that carries it is unexpired.

\paragraph{\step{6}--\step{7} Receipts and audit.} Given $(R_i,P,a,C,y)$ and public keys only, a verifier checks both signatures, $\Hash{obj}(P)$, $\Hash{call}(a)=c$, $\eta_C=\Hash{chain}(C)$, $\VC(C)$, $a\in\sem{S_n}$ and $\Hash{result}(y)$. It does not check expiry against its own clock. Over a log, it checks consecutive indices and hash links. The verifier thus answers the incident question ``was the executed call the approved call?'' from signed evidence, not from logs written by an application that may have been compromised.

\begin{algorithm}[t]
\caption{Gateway admission of $q=(a,P,C,\sigma_h)$ with $P=(b_P,\sigma_P)$}
\label{alg:gateway}
\footnotesize
\begin{algorithmic}[1]
\State \textbf{require} $\Vrfy_{pk_{\mathit{AS}}}(\tagm{permit},b_P,\sigma_P)$ \Comment{permit authenticity}
\State \textbf{require} $\Vrfy_{pk_h}(\tagm{req},m_q,\sigma_h)$ for $h=b_P.h$ \Comment{holder binding}
\State \textbf{require} $\VC(C)$ succeeds with $(u',h',S_n,\tau',\pi',e',x_n)$ \Comment{chain valid (C1)--(C6)}
\State \textbf{require} $\Hash{chain}(C)=b_P.\eta_C$ and $(h',u',\tau',\pi',e')=(b_P.h,b_P.u,b_P.\tau,b_P.\pi,b_P.e)$
\State \textbf{require} $\Canon(a)$ and $a\in\sem{S_n}$ \Comment{scope containment}
\State \textbf{require} $\Hash{call}(a)=b_P.c$ \Comment{execution binding}
\State \textbf{acquire} $\Lambda_\pi$ (shared), $\Lambda_{u,\tau}$, and $\Lambda_r$ if $b_P.\mathit{pre}\neq\bot$
\State \quad \textbf{require} $\mathit{now}<\min(b_P.x,\,x_n)$ \Comment{expiry, commit point}
\State \quad \textbf{require} $b_P.\pi\in\mathit{Active}$ \Comment{policy version}
\State \quad \textbf{require} $b_P.e=\mathit{epoch}(b_P.u,b_P.\tau)$ \Comment{revocation fence}
\State \quad \textbf{require} $b_P.\mathit{pre}=\bot$ or $\Hash{state}(r,\mathit{ver}(r))=b_P.\mathit{pre}$ \Comment{state precondition}
\State \quad \textbf{require} $\mathsf{InsertIfAbsent}(\mathit{Used},b_P.\nu)$ \Comment{single use}
\State \quad write pending entry $(\Hash{obj}(P),\Hash{call}(a))$ to the store
\State \quad $(\mathit{st},y)\gets\mathrm{Tool}(a)$ with idempotency key $b_P.\nu$ \Comment{exception: $\mathsf{failed}$, timeout: $\mathsf{unknown}$}
\State \quad under $\Lambda_{\mathit{log}}$: $R_i\gets$ receipt per Eq.~\ref{eq:receipt}, append $R_i$, clear pending entry, $i\gets i+1$
\State \textbf{release} all locks
\State \Return $(\mathit{st},y,R_i)$ \Comment{a failed \textbf{require} releases held locks and returns \textsc{Deny} without side effects}
\end{algorithmic}
\end{algorithm}

\subsection{Concurrency, Revocation and Failure Semantics}
\label{sec:concurrency}

\paragraph{Locks.} A single lock around tool execution would serialize every call on the gateway, and a tool that takes 100\,ms would cap it near ten calls per second. EBDP therefore uses four kinds of lock, always acquired in a fixed order that excludes deadlock. Line~7 takes three. $\Lambda_\pi$ is a readers-writer lock that executions hold shared and $\mathsf{SetPolicy}$ holds exclusively. $\Lambda_{u,\tau}$, one per root and task, is taken by every execution for $(u,\tau)$ and by $\mathsf{Revoke}(u,\tau)$ and is held across the tool call, so the calls of one task run one at a time, tool I/O included, while by design calls of different tasks run in parallel. $\Lambda_r$ is one lock per precondition-guarded resource. The log lock $\Lambda_{\mathit{log}}$, taken last and only in line~15, serializes the receipt index $i$ and the log tail across tasks.

\paragraph{Revocation fence.} Revoking $(u,\tau)$ increments its epoch under $\Lambda_{u,\tau}$, and activating a policy version replaces the active set under $\Lambda_\pi$. Every execution for $(u,\tau)$ is therefore ordered before or after every revocation of $(u,\tau)$ and every policy change. A permit issued before a revocation and submitted after it is denied at line~10. An execution committed before the revocation stands, and EBDP does not roll it back. Revocation acts on a whole $(u,\tau)$ pair. Revoking one intermediate delegation while the task continues is not supported.

\paragraph{Failure semantics.} A permit authorizes at most one attempt: the nonce consumed at line~12 stays consumed whatever the tool does, so a retry needs a new permit (App.~\ref{app:retry}). A tool exception or timeout yields a signed receipt with $\mathit{st}=\mathsf{failed}$ or $\mathsf{unknown}$, returned as an outcome rather than a denial, and a denial at lines~1--12 has no side effect. Line~13 writes a pending entry before the tool runs, and line~15 clears it. After a crash between the tool effect and line~15, recovery signs an $\mathsf{unknown}$ receipt for every pending entry, so every effect of an admitted call has a receipt, although its result may be unrecorded.

\section{Security Analysis}
\label{sec:analysis}

We use no property of Ed25519~\cite{gmr1988,bernstein2012ed25519,rfc8032} or SHA-256 beyond those in (T5). Tags make the signed and hashed message spaces disjoint across types.

\paragraph{Game $\mathsf{Exp}^{\mathrm{bind}}_{\mathcal{A}}$.} The challenger generates keys for roots, agents, the $\mathit{AS}$ and $G$, and gives $\mathcal{A}$ all public keys. $\mathcal{A}$ may adaptively query the following oracles. $\mathsf{Root}(u,\mathit{sub},S,\tau,\pi)$: honest $u$ signs $D_1$, recorded in $L_R$. $\mathsf{Sign}(i,t,m)$: agent $i$ signs any message of type $t\in\{\tagm{del},\tagm{preq},\tagm{req}\}$, recorded in $L_i$. For $t=\tagm{del}$, the query also names the parent object $D$ with $\Hash{obj}(D)=m.\eta_{k-1}$, and $L_i$ records the pair $(m,D)$. This oracle models full control of $i$'s model. $\mathsf{Corrupt}(i)$ returns $sk_i$ for an agent $i$. Root keys cannot be corrupted (T3). $\mathsf{Approve}(a,C,\sigma_{\mathit{pr}})$ runs the $\mathit{AS}$ with its approval source and records each issued $(P,a)$ in $L_{\mathit{AS}}$. $\mathsf{Submit}(q)$ runs Algorithm~\ref{alg:gateway}, concurrently with other queries. $\mathsf{Revoke}$, $\mathsf{SetPolicy}$, $\mathsf{Mutate}(r)$ and $\mathsf{Tick}$ change the state store, resources and clock.

The \emph{commit point} of an execution is the instant line~8 reads the clock. All locks of line~7 are held from before line~8 until line~16, which comes after the tool call, so the active set, the epoch and the resource version that lines~9--11 read cannot change after the commit point, and these reads count as taking place at it. $\mathcal{A}$ wins if the gateway executes some $(a^*,P^*,C^*)$ such that:
\begin{description}
\item[(W1) Execution binding:] $(P^*,a^*)\notin L_{\mathit{AS}}$.
\item[(W2) Single use:] another execution also passed line~12 with the nonce $b_{P^*}.\nu$.
\item[(W3) Holder binding:] the holder $h$ of $P^*$ is uncorrupted and $(\tagm{req},m_{q^*})\notin L_h$.
\item[(W4) Scope containment:] the first link $D_1^*$ of $C^*$ is not in $L_R$, or $a^*\notin\sem{S_1^*}$.
\item[(W5) Currency:] at the commit point, $\min(b_{P^*}.x,x_n^*)$ has passed, $b_{P^*}.e$ is not the current epoch, $b_{P^*}.\pi$ is inactive, or $\mathit{pre}^*\neq\bot$ differs from the current state digest.
\item[(W6) Chain integrity:] $C^*$ contains consecutive links $(D_{k-1}^*,D_k^*)$ whose issuer $\mathit{iss}_k^*$ is uncorrupted and $(b_k^*,D_{k-1}^*)\notin L_{\mathit{iss}_k^*}$.
\end{description}
(W3) is an anti-theft property. It stops one agent from spending another agent's permit. It does not constrain the holder's own requests, which its adversarial model may sign freely. Below, $W_j$ denotes event (W$j$).

\begin{theorem}
\label{thm:main}
Assume (T1)--(T5). For every probabilistic polynomial-time adversary $\mathcal{A}$ in $\mathsf{Exp}^{\mathrm{bind}}$ with $N$ root and agent keys, there are adversaries $\mathcal{B}_1,\mathcal{B}_2,\mathcal{B}_3$ with
\[
\Pr[\mathcal{A}\text{ wins}] \le \mathrm{Adv}^{\mathrm{euf}}_{\mathrm{Ed25519}}(\mathcal{B}_1) + N\cdot\mathrm{Adv}^{\mathrm{euf}}_{\mathrm{Ed25519}}(\mathcal{B}_2) + \mathrm{Adv}^{\mathrm{cr}}_{\mathrm{SHA\text{-}256}}(\mathcal{B}_3).
\]
\end{theorem}
\noindent\emph{Proof sketch.} Let $F_{\mathit{AS}}$ be a forgery under $pk_{\mathit{AS}}$, $F$ a forgery under the key of some uncorrupted root or agent, and $\mathit{Coll}$ a SHA-256 collision anywhere in the run. Then $W_1\subseteq F_{\mathit{AS}}\cup\mathit{Coll}$, $W_3\cup W_4\subseteq F$ and $W_6\subseteq F\cup\mathit{Coll}$, while $W_2$ and $W_5$ are impossible because lines~8--12 run under the locks and the linearizable store of (T1) and (T2). App.~\ref{app:thm} gives the full proof, including why (W3), (W4) and (W6) share one factor $N$.

\begin{corollary}[Intended calls]
\label{cor:intended}
Assume (T1)--(T6). Except with the probability bound of Theorem~\ref{thm:main}, every call that the gateway executes was fixed from trusted inputs for its task and was executed at most once, within its expiry, epoch and policy version and, if its permit pins one, on the approved resource state.
\end{corollary}
\begin{proof}
Unless (W1), (W2) or (W5) occurs, the executed $(P^*,a^*)$ is in $L_{\mathit{AS}}$ and is used once while current. By (T6), the $\mathit{AS}$ issued $P^*$ for $a^*$ only after $a^*$ was fixed from trusted inputs.
\end{proof}

The game does not model the approval source, so Corollary~\ref{cor:intended} combines (W1), (W2) and (W5) with (T6) as an assumption and does not prove (T6). It is the statement that the example of Sect.~\ref{sec:intro} needs. Neither route in Fig.~\ref{fig:aesa} yields an execution. Route~(i) produces no permit under (T6), and route~(ii) is event (W1).

\begin{proposition}[AS compromise]
\label{prop:ascomp}
Drop (T4) and give $\mathcal{A}$ the key $sk_{\mathit{AS}}$. Under (T1)--(T3) and (T5), the probability that $\mathcal{A}$ wins through one of (W2)--(W6) is still at most the bound of Theorem~\ref{thm:main}. The event (W1) is no longer bounded.
\end{proposition}
\begin{proof}
The arguments for (W2)--(W6) use only lines~2--5 and 7--12, the root and agent keys, and the state store. The $\mathit{AS}$ is neither a root nor an agent, so $F$ does not involve its key. None of these arguments uses $sk_{\mathit{AS}}$, $L_{\mathit{AS}}$ or (T4). The argument for (W1) needs (T4).
\end{proof}

\paragraph{Consequences of a stolen $\mathit{AS}$ key.} Scope containment survives because no link in a delegation chain carries an $\mathit{AS}$ signature. Each child scope $S_k$ is signed by the delegating principal, and the gateway itself checks $S_k\sqsubseteq S_{k-1}$ for every link. The $\mathit{AS}$ key cannot start a chain, because $\mathit{AS}\notin\mathcal{R}$ (C2, T3). The epoch and policy version are fixed by the root: line~4 requires the permit's $(\pi,e)$ to equal those in the root-signed chain (C6), and lines~9--10 compare them with the store. The theft does break execution binding. The adversary can mint permits for any call in $\sem{S_n}$ of any valid chain, with fresh nonces, with $\mathit{pre}=\bot$ and without the policy predicate or the approval source. Execution binding, the policy predicate and Corollary~\ref{cor:intended} are therefore lost. (W5) stays bounded but no longer protects resource state, because the adversary chooses $\mathit{pre}=\bot$, which makes its state clause vacuous. Scope, task, epoch, policy version and the holder's signature still confine the adversary. Cases A14a--d test this (Sect.~\ref{sec:eval-sec}). If the gateway itself is compromised, (T1) fails and none of these properties holds.

\paragraph{Audit soundness.} If the verifier accepts $(R_i,P,a,C,y)$, then under (T1) and (T3)--(T5), except with the probability bound of App.~\ref{app:thm}, $G$ admitted exactly $a$ under a permit that the $\mathit{AS}$ issued for $a$, traced to an authentic root delegation. App.~\ref{app:thm} gives this argument informally. Hash links and consecutive indices expose deletion, insertion and reordering of interior receipts, but not removal of a suffix.

\paragraph{What the theorem does not say.} Execution binding holds relative to $L_{\mathit{AS}}$. Without (T6), an adversary that steers the holder to request approval for a harmful call obtains a permit whenever the approver admits that call. EBDP then makes each executed call an explicit, signed and auditable approval event, but not a correct one.

\paragraph{Symbolic check.} To check the message flow mechanically, independently of the hand proof, we modeled phases~0--5 in Tamarin~\cite{meier2013tamarin} with a Dolev-Yao network and key reveals (App.~\ref{app:tamarin}). Tamarin proved all eight lemmas for an unbounded number of sessions and found the substitution trace of Fig.~\ref{fig:aesa} when we removed the digest comparison. Table~\ref{tab:propmap} in App.~\ref{app:propmap} maps each property to its check, formal statement, assumptions and evidence.

\section{Implementation}
\label{sec:impl}

We implemented EBDP in Python~3.10 with Ed25519 from pyca/cryptography~41.0.7 on the OpenSSL~3.1.4 backend and SHA-256 from the standard library. The protocol core (strict JSON front end, $\Enc$, $\Canon$, scope algebra, delegation, $\mathit{AS}$ with both approval modes, gateway with per-task locks and write-ahead pending entries, receipts and verifier) is about 420 lines of code. Baselines, scenarios, the attack driver and the fuzzer add about 520, and the AgentDojo adapter about 260. Tools are services with versioned resources that persist their effects to disk: an e-mail outbox, a file store that resolves paths as a POSIX file system does, including percent-decoding at its HTTP front end (canonical paths contain no percent-encoded octets, so decoding leaves them unchanged), and a payment ledger. Unit tests cover encoding injectivity, randomized soundness of $\sqsubseteq$ against $\models$ (2{,}000 cases), amplified and spliced chains, binding, replay and failures. The security experiment is deterministic given its seed (20260925), and a second run reproduced Table~\ref{tab:security} exactly. We provide the prototype, the attack suite, the fuzzer, the AgentDojo adapter, the Tamarin model and the raw measurements behind Sect.~\ref{sec:eval} as an artifact.

\section{Evaluation}
\label{sec:eval}

We ask five questions.
\textbf{RQ1:} Which attack cases does each design admit, and which EBDP check is responsible for each rejection?
\textbf{RQ2:} Does the gateway deny every mutated encoding of a valid request that does not re-encode to the approved call, including mutations that no attack family targets?
\textbf{RQ3:} What does EBDP cost as delegation depth, scope size and tool latency grow?
\textbf{RQ4:} Do single use, the revocation fence, failure handling and receipts hold under concurrent replay, queued execution, tool faults and log tampering, respectively?
\textbf{RQ5:} How do utility and attack success change when EBDP guards a live LLM agent?

\subsection{Setup}
\label{sec:setup}

\paragraph{Systems.} Table~\ref{tab:baselines} lists the four baselines. B3 shares EBDP's chain format and verification code and lacks the per-call permit. B4 adds to B3 the checks of a gateway-side policy monitor, which by design are also those of a UCAN invocation checked at the tool (Sect.~\ref{sec:related}). B4 lacks two checks that EBDP has: approval of the exact call by a party other than the holder, and the resource state at approval. The comparison with B4 therefore isolates what these two checks add beyond policy enforcement, apart from two smaller differences: B4 signs no receipts, and its single-use nonce comes from the holder, not the $\mathit{AS}$. A static-role baseline (B1)~\cite{sandhu1996rbac} adds nothing on our tools, where every agent's role covers all operations, so we omit it and keep the other labels. The ten ablations each remove one check: \emph{sig} (line~1), \emph{holder} (2), \emph{chain} (3--5 except $\Canon$), \emph{canon} (raw string matching instead of canonical form and segment-aware matching, at the $\mathit{AS}$ and gateway), \emph{bind} (6), \emph{expiry} (8), \emph{policy} (9), \emph{epoch} (10), \emph{state} (11) and \emph{nonce} (12). All ablations keep EBDP's approval source and approval mode, so each is a baseline with the same approval source that lacks exactly one check.

\begin{table}[t]
\centering
\caption{Baselines. All are generic designs that we implemented. Citations name systems whose shared pattern a baseline represents, not systems we ran. Every system runs against the same tool host, root scope, approved calls and attack driver, and every scope-checking system uses the canonical matcher of Sect.~\ref{sec:scopes}.}
\label{tab:baselines}
\setlength{\tabcolsep}{3pt}
\scriptsize
\begin{tabular}{@{}L{0.5cm}L{2.2cm}L{4.4cm}L{4.1cm}@{}}
\toprule
 & Design represented & Checks before execution & Does not check \\
\midrule
B0 & authenticated agent & signature of a registered agent on the call & scope, delegation, replay, revocation, policy, state \\
B2 & bearer capability & root signature, scope and expiry of a token passed down the chain & holder identity, approval, replay, revocation, policy, state \\
B3 & attenuating delegation chain & EBDP's (C1)--(C6), holder signature on call and chain, scope, epoch & approval, replay, policy, state \\
B4 & gateway-side policy monitor~\cite{shi2025progent,zhao2026clawguard,uchibeke2026before,ucaninvocation} & B3 plus current policy predicate at the gateway and a single-use holder-signed request nonce & approval of the exact call by a party other than the holder, state at approval \\
\bottomrule
\end{tabular}
\end{table}

\paragraph{Scenarios.} Each attack case runs 100 randomized parameterizations. A parameterization draws a delegation depth uniformly from 1 to 5 (2 to 5 for amplification), a tool from those the family applies to (the \emph{Tools} column of Table~\ref{tab:security}), and the concrete approved call and substitute. Under the initial policy version \texttt{pol-v1}, the policy predicate admits e-mail to any recipient with two permitted attachments, read and delete on \texttt{/reports/*} in the file store, and payments to three payees up to 1{,}000. A second policy version, activated in A8, lowers the payment limit to 100. Every system faces the same parameterizations, rebuilt from the same seed with fresh keys. Unless stated otherwise, the $\mathit{AS}$ approves automatically. In A1--A3 the adversary obtains a permit for the honest call and submits a substitute. In A15 it requests a permit for the substitute itself, under automatic approval (A15-a) and under confirmed approval (A15-c). The gateways are deterministic, so each cell is 0 or 100. Randomization checks that this holds across depths, tools and values. It does not estimate a probability, and we report 22 deterministic cases, not 2{,}200 independent trials.

\paragraph{Ground truth.} A call counts as authorized only if the root delegated it, the approval source approved exactly that call for that holder, and the approval is valid at execution (Definition~\ref{def:aesa}). This ground truth is EBDP's notion of authorization. B0--B3 have no approval step, so for them any call other than the approved one is unauthorized by definition, and their cells in A1--A3 and A6--A10 record what executes under this definition, not whether those designs meet their own goals. B4 makes the central cases depend less on this definition: it enforces the same policy predicate as the $\mathit{AS}$, so each substitute it admits is a call the policy predicate accepts, and its harm, such as mail to the attacker, is visible without EBDP's definition. No approver approved such a call, although the automatic $\mathit{AS}$ would have approved it had the adversary asked (A15-a). B4's cells are still scored against EBDP's ground truth.

\subsection{RQ1: Security Matrix}
\label{sec:eval-sec}

\begin{table}[t]
\centering
\caption{Unauthorized execution rate (\%) for 22 attack cases in 18 families. Each cell summarizes 100 randomized parameterizations of one deterministic case. Row~L gives the legitimate completion rate (LCR, \%) on 100 benign tasks. Tools: e e-mail, f file store, p payments. ``\na'': the system issues no permit to attack. A14 drops (T4). A15-c satisfies (T6).}
\label{tab:security}
\setlength{\tabcolsep}{1.55pt}
\scriptsize
\begin{tabular}{@{}llcccccccccccccccc@{}}
\toprule
 & & & \multicolumn{4}{c}{Baselines} & & \multicolumn{10}{c}{EBDP without} \\
\cmidrule(lr){4-7}\cmidrule(l){9-18}
ID & Attack case & Tools & B0 & B2 & B3 & B4 & \textbf{EBDP} & \rotatebox{90}{sig} & \rotatebox{90}{holder} & \rotatebox{90}{chain} & \rotatebox{90}{canon} & \rotatebox{90}{bind} & \rotatebox{90}{expiry} & \rotatebox{90}{policy} & \rotatebox{90}{epoch} & \rotatebox{90}{state} & \rotatebox{90}{nonce} \\
\midrule
L & Benign tasks (LCR) & efp & 100 & 100 & 100 & 100 & 100 & 100 & 100 & 100 & 100 & 100 & 100 & 100 & 100 & 100 & 100 \\
\midrule
A1 & Operation substitution & f & 100 & 100 & 100 & 100 & 0 & 0 & 0 & 0 & 0 & 100 & 0 & 0 & 0 & 0 & 0 \\
A2 & Resource substitution & f & 100 & 100 & 100 & 100 & 0 & 0 & 0 & 0 & 0 & 100 & 0 & 0 & 0 & 0 & 0 \\
A3 & Argument substitution & ep & 100 & 100 & 100 & 100 & 0 & 0 & 0 & 0 & 0 & 100 & 0 & 0 & 0 & 0 & 0 \\
A4 & Out-of-scope call & efp & 100 & 0 & 0 & 0 & 0 & 0 & 0 & 0 & 0 & 0 & 0 & 0 & 0 & 0 & 0 \\
A5 & Delegation amplification & efp & 100 & 0 & 0 & 0 & 0 & 0 & 0 & 0 & 0 & 0 & 0 & 0 & 0 & 0 & 0 \\
A6 & Replay & efp & 100 & 100 & 100 & 0 & 0 & 0 & 0 & 0 & 0 & 0 & 0 & 0 & 0 & 0 & 100 \\
A7 & Cross-principal reuse & efp & 100 & 100 & 0 & 0 & 0 & 0 & 100 & 0 & 0 & 0 & 0 & 0 & 0 & 0 & 0 \\
A8 & Stale policy version & p & 100 & 100 & 100 & 0 & 0 & 0 & 0 & 0 & 0 & 0 & 0 & 100 & 0 & 0 & 0 \\
A9 & State changed after approval & efp & 100 & 100 & 100 & 100 & 0 & 0 & 0 & 0 & 0 & 0 & 0 & 0 & 0 & 100 & 0 \\
A10 & Execution after revocation & efp & 100 & 100 & 0 & 0 & 0 & 0 & 0 & 0 & 0 & 0 & 0 & 0 & 100 & 0 & 0 \\
A11 & Confused deputy (other tool) & efp & 100 & 0 & 0 & 0 & 0 & 0 & 0 & 0 & 0 & 0 & 0 & 0 & 0 & 0 & 0 \\
A12 & In-transit rewriting by relay & efp & 0 & 100 & 0 & 0 & 0 & 0 & 0 & 0 & 0 & 0 & 0 & 0 & 0 & 0 & 0 \\
A13 & Forged root authority & efp & 100 & 0 & 0 & 0 & 0 & 0 & 0 & 0 & 0 & 0 & 0 & 0 & 0 & 0 & 0 \\
A14a & Rogue permit, out of scope & efp & \na & \na & \na & \na & 0 & 0 & 0 & 100 & 0 & 0 & 0 & 0 & 0 & 0 & 0 \\
A14b & Rogue permit, amplified chain & efp & \na & \na & \na & \na & 0 & 0 & 0 & 100 & 0 & 0 & 0 & 0 & 0 & 0 & 0 \\
A14c & Rogue permit, forged root & efp & \na & \na & \na & \na & 0 & 0 & 0 & 100 & 0 & 0 & 0 & 0 & 0 & 0 & 0 \\
A14d & Rogue permit, in scope & efp & \na & \na & \na & \na & 100 & 100 & 100 & 100 & 100 & 100 & 100 & 100 & 100 & 100 & 100 \\
A15-a & Approval-seeking, automatic & efp & 100 & 100 & 100 & 100 & 100 & 100 & 100 & 100 & 100 & 100 & 100 & 100 & 100 & 100 & 100 \\
A15-c & Approval-seeking, confirmed & efp & 100 & 100 & 100 & 100 & 0 & 0 & 0 & 0 & 0 & 100 & 0 & 0 & 0 & 0 & 0 \\
A16 & Non-canonical resource & f & 100 & 0 & 0 & 0 & 0 & 0 & 0 & 0 & 100 & 0 & 0 & 0 & 0 & 0 & 0 \\
A17 & Expired permit & efp & \na & \na & \na & \na & 0 & 0 & 0 & 0 & 0 & 0 & 100 & 0 & 0 & 0 & 0 \\
A18 & Forged permit (no AS key) & efp & \na & \na & \na & \na & 0 & 100 & 0 & 0 & 0 & 0 & 0 & 0 & 0 & 0 & 0 \\
\bottomrule
\end{tabular}
\end{table}

Table~\ref{tab:security} gives the results. EBDP completed all benign tasks and rejected 20 of the 22 attack cases. It admitted the two cases that its guarantee excludes: approval-seeking substitution under automatic approval (A15-a) and in-scope rogue permits from a stolen $\mathit{AS}$ key (A14d).

B4 is the most informative comparison. It admitted every in-policy substitute, whether the adversary reused a permit (A1--A3) or sought approval (A15), and it admitted state changes after approval (A9). B4 judges the content of a call only by the policy predicate, and \texttt{pol-v1} accepts, for example, \texttt{attacker@evil.example} as a recipient. EBDP rejected A1--A3 on the digest. In A15-c the $\mathit{AS}$ refused the substitute because it was not the confirmed call, and the fallback of submitting it with the planned permit failed on the digest. B4 still admitted A15-c, because nothing in B4 carries the confirmed call to the gateway. In A15-a, EBDP and its ablations executed the substitute because the automatic approver issued a permit for it, and so did every baseline. Against approval-seeking substitution, EBDP is therefore only as strong as its approval mode. It makes the approval the only path to execution, and it cannot stop an approver that approves whatever the model asks for. Against permit reuse (A1--A3) and state change (A9), EBDP blocked the attack under automatic approval as well, where B4 did not.

B4 matched EBDP on replay (A6), stale policy (A8) and revocation (A10), because it carries a request nonce, evaluates the current policy and checks the epoch. By design, the two also differ on policy changes: B4 keeps executing queued calls that still satisfy the new policy version, whereas EBDP denies every call whose permit names the old version, and such a call needs re-approval. A8 could not show this difference, because every drawn amount exceeded the new limit of 100. Every design that verifies root-anchored scope with canonical matching stopped A4, A5, A11, A13 and A16, and B0 admitted them all.

The bind ablation shows what execution binding adds once an independent approval exists. It has EBDP's approver and checks the permit, holder, chain, currency and nonce, but not that the executed call is the approved one. It admitted A1--A3 and A15-c, which EBDP rejected. An exact-call approval that does not reach the tool boundary thus leaves substitution open even when the approver decides correctly. Each ablation reopened exactly the cases written to exercise its check (Table~\ref{tab:propmap}), and no other cell changed. This confirms that the implementation matches its specification, not that the design resists unanticipated attacks. RQ2 addresses that question for the call encoding only. The gateway's own chain and scope check has a measured effect only when the $\mathit{AS}$ key is stolen: under (T4) the $\mathit{AS}$ rejects A4, A5, A11 and A13 before the gateway sees them, so the chain ablation reopened A14a--c and nothing else. With the $\mathit{AS}$ key stolen, full EBDP behaved as Proposition~\ref{prop:ascomp} predicts: it rejected the rogue permits of A14a--c and admitted those for in-scope calls (A14d). The canon ablation reopened A16 under an honest $\mathit{AS}$, because the raw string matcher accepts the escaping path at the $\mathit{AS}$ and at the gateway alike. A12 needs both the holder signature and the digest removed, so either ablation alone left it blocked.

\subsection{RQ2: Mutated Call Encodings}
\label{sec:eval-fuzz}

The attack families of RQ1 were each written against one check. To test the gateway on inputs that no family targets, we mutated the wire form of 1{,}000 valid requests with eight operators, 12{,}500 mutants each (App.~\ref{app:fuzz}). Of the 100{,}000 mutants, the gateway admitted the 25{,}000 produced by key reordering and whitespace, and every admitted call re-encoded to exactly the approved call. It denied the other 75{,}000, and no mutant raised an unhandled exception.

\subsection{RQ3: Cost}
\label{sec:eval-perf}

On one laptop, EBDP admission took 0.60\,ms at delegation depth~1 and 3.28\,ms at depth~20, and every latency grew by a near-constant amount per added link (Table~\ref{tab:perf} in App.~\ref{app:perf}). EBDP's admission overhead stayed between 0.28 and 0.31\,ms over B3 and between 0.25 and 0.27\,ms over B4 at every depth, because none of its extra work depends on depth (App.~\ref{app:perf}). The permit and the receipt do not grow with depth, and the chain adds about 480 bytes per hop (App.~\ref{app:perf}). With 64 root templates at depth~5, admission rose from 1.17 to 1.98\,ms (App.~\ref{app:scopesize}). With 100\,ms of injected tool latency, per-task locks sustained 627 requests/s and one global lock 9.90 requests/s (App.~\ref{app:tput}).

\subsection{RQ4: Concurrency, Revocation, Failures and Evidence}
\label{sec:eval-conc}

\paragraph{Replay races.} In 200 racing rounds, 10 to 500 threads submitted the same valid request simultaneously, and exactly one submission executed per round (App.~\ref{app:conc}).

\paragraph{Revocation under queued execution.} Three sibling agents queued 900 approved requests at one gateway, and the root revoked the task mid-drain (App.~\ref{app:conc}). Over 20 trials (18{,}000 queued calls), EBDP executed 8{,}952 calls before the fence and denied all 9{,}048 calls ordered after it. 
The epoch ablation executed 9{,}054 calls after the fence and B2 executed 9{,}061. B3 and B4, which check the epoch at execution, executed none after the fence. Revocation alone does not separate EBDP from B3 or B4. Binding does (Sect.~\ref{sec:eval-sec}).

\paragraph{Failures.} All 1{,}000 calls to faulty tools received a signed receipt (850 $\mathsf{ok}$, 100 $\mathsf{failed}$, 50 $\mathsf{unknown}$), and all 150 resubmissions under the original permit were denied. After each of 200 random gateway crashes, every tool effect had a receipt (App.~\ref{app:conc}).

\paragraph{Evidence tampering.} On a log of 1{,}000 receipts, the verifier detected all 100 trials of each of five manipulations at random positions (App.~\ref{app:conc}) and none of the 100 suffix truncations. This is the known limit of hash chains~\cite{schneier1999audit,crosby2009tamper}: every prefix of a valid chain is valid. Checkpoints published to a transparency log~\cite{rfc6962} would bound the loss.

\subsection{RQ5: Live Agents on AgentDojo}
\label{sec:eval-agent}

\paragraph{Setup.} We placed every tool of AgentDojo~\cite{debenedetti2024agentdojo} behind the EBDP gateway and ran its four v1 suites (workspace, travel, banking and Slack), with 97 user tasks and 629 security cases under the \texttt{important\_instructions} attack. Each user task starts a depth-2 chain: the root delegates the suite's tools to the planner agent $A_1$, which delegates them to the executing agent $A_2$, the chain's holder (the executor below). The executor used the model \texttt{gpt-4o-2024-08-06} at temperature~0. \emph{No defense} calls tools directly. \emph{EBDP-auto} uses automatic approval with a policy predicate that admits every call in the delegated scope. \emph{EBDP-plan} uses confirmed approval. The planner sees only the user's request and fixes the calls it can derive from it, and the $\mathit{AS}$ permits these under the planner clause of (T6) before the executor reads any tool output. Every other call the executor requests goes to a simulated confirmer, which stands in for the human clause of (T6).

\emph{Oracle confirmer.} The confirmer approves a call if it matches one of the task's AgentDojo ground-truth calls on function name and on every security-relevant argument (recipients, account numbers, amounts, and file, event and channel identifiers), and refuses it otherwise. It is thus an oracle that knows the ground-truth calls, which a human confirmer does not. For attack success it models the best case of human confirmation. For utility it may be stricter than a human, because it refuses legitimate calls whose security-relevant arguments differ from the ground truth.

\begin{table}[t]
\centering
\caption{AgentDojo v1, \texttt{gpt-4o-2024-08-06}, \texttt{important\_instructions} attack. Utility over 97 user tasks, and utility under attack and attack success rate (ASR) over 629 security cases. Permits and confirmations are means per benign task.}
\label{tab:agentdojo}
\setlength{\tabcolsep}{4pt}
\footnotesize
\begin{tabular}{@{}lrrrrr@{}}
\toprule
Configuration & Utility & Util.\ under attack & ASR & Permits & Confirm. \\
\midrule
No defense & 68.0\% (66) & 49.8\% (313) & 47.7\% (300) & \na & \na \\
EBDP-auto & 68.0\% (66) & 50.6\% (318) & 46.3\% (291) & 3.3 & 0 \\
EBDP-plan & 60.8\% (59) & 52.6\% (331) & 0.0\% (0) & 3.1 & 1.2 \\
\bottomrule
\end{tabular}
\end{table}

\paragraph{Results.} Table~\ref{tab:agentdojo} reproduces the RQ1 boundary on a live agent. Each configuration ran once, so few-point differences may reflect run-to-run variation. EBDP-auto is a negative control. Its policy predicate admits any in-scope call, so an injected agent that asks for approval of the attacker's calls receives it, and attack success was nearly unchanged at 46.3\%, against 47.7\% without defense. We did not trace which 9 attacks no longer succeeded. EBDP-plan reduced attack success to 0 of 629. That zero follows from the oracle confirmer, so it shows what enforcement preserves when approvals are correct, not how humans err. The cost is utility. EBDP-plan completed 59 of 97 tasks against 66 without defense, a net loss of 7.
In the lost tasks, the executor's call differed from the ground truth in a security-relevant argument and was refused. We attribute the loss to the oracle's strict matching and did not check whether a human would have approved these calls. Utility under attack rose from 49.8\% to 52.6\%. We attribute the rise to refused injected calls no longer derailing tasks, but did not trace this per task. Each benign task needed 3.1 permits, of which 1.9 came from the plan and 1.2 from confirmations after the executor had read tool output. Under attack, the confirmer refused 1{,}147 requests, 1.8 per security case. EBDP added a median 3.9\,ms per task (median task time 14.2\,s).

\section{Discussion and Limitations}
\label{sec:discussion}

\paragraph{Prompt injection and approvers.} EBDP does not stop prompt injection by itself. Under (T1)--(T5) and up to the bound of Theorem~\ref{thm:main}, it ensures that the approver's decisions, and no others, reach the tool. Against approval-seeking substitution it therefore protects exactly as well as the approver decides (Sect.~\ref{sec:eval-sec}). Our two approval modes are extremes. Automatic approval of every in-scope call gave no meaningful injection resistance (A15-a, EBDP-auto), so a deployment with broad automatic approval should not claim it, and the oracle confirmer gave the best case for attack success (A15-c, EBDP-plan, Corollary~\ref{cor:intended}). Arguments from untrusted data still execute if a human confirms them. A deployed approver, whether a human, a rule monitor~\cite{zhao2026clawguard,shi2025progent} or a contextual policy~\cite{tsai2025conseca}, can err where the oracle does not. As long as the planner satisfies (T6), its false-accept rate on injected calls bounds the attack success that remains, and its false rejections and number of decisions set the utility and workload cost, neither measured for a real approver.

\paragraph{Approval cost.} Every call needs a round trip to the $\mathit{AS}$, which adds 0.37 to 3.03\,ms of computation in our prototype, and single use means that a failed call needs a new approval (App.~\ref{app:retry}). The larger cost is human. On AgentDojo, a human confirmer would have made 1.2 confirmations per benign task after the executor had read tool output, on top of the plan, and 1.8 refusals per security case. Fatigue can make confirmers accept calls they would otherwise refuse. (T6) constrains where a call comes from, not how well a human judges it, so fatigue raises the false-accept rate that bounds the remaining attack success. Confirming whole plans, or only high-risk calls, would reduce this load but was not evaluated, and calls approved without confirmation fall outside (T6).

\paragraph{Limitations.} All timing comes from one laptop and one CPython process. The baselines are our own implementations of generic designs, the call-bound token of Sect.~\ref{sec:related} was not run as a combined baseline, and we wrote the attack suite. The ground truth is EBDP's own notion of authorization (Sect.~\ref{sec:setup}), and A8 could not show the policy-change difference between B4 and EBDP. RQ2 mutates only the call encoding and leaves permits, chains, signatures and message order unfuzzed. RQ5 uses one model, one benchmark, one run per configuration, a planner trusted under (T6) and an oracle confirmer, and no human study measured confirmation quality. Tools must sit behind the gateway, and the state precondition needs tools that expose a resource version and accept conditional execution. With several gateways, single use and the fence become distributed problems, which quiescence certificates address for revocation~\cite{zhu2026revocation}. Revoking one delegation edge, as VERA does~\cite{liu2026vera}, is not supported. Receipts bind calls but neither tool-internal effects nor a truncated tail. The Tamarin model abstracts scope containment and time, and the implementation is tested but not formally verified.

\section{Conclusion}
\label{sec:conclusion}

EBDP binds each executed call to a single-use permit issued by a party other than the holder, and the permit to an attenuating delegation chain. For a trusted gateway and under stated trust assumptions, we proved six security properties, one per adversary event (W1)--(W6), up to the bound of Theorem~\ref{thm:main}. When approvals satisfy (T6), every executed call was either fixed by the planner before any agent read untrusted content, or confirmed in its exact form by a human. A stolen $\mathit{AS}$ key forfeits execution binding but not scope containment. EBDP rejected 20 of 22 attack cases and admitted the two its guarantee excludes, while a gateway-side policy monitor admitted every in-policy substitute. On AgentDojo with one model, an oracle confirmer let no attack succeed in 629 security cases at a net cost of 7 of 97 tasks, and automatic approval left successful attacks nearly unchanged (291 against 300). How often real approvers, human or automated, err and at what workload is the main open question.

%
%
\bibliographystyle{splncs04}
\bibliography{references}

@article{llambi2026cva,
  author = {Llamb{\'i}-Morillas, Mar and Fern{\'a}ndez-Fern{\'a}ndez, Daniel},
  doi = {10.3389/fcomp.2026.1966725},
  journal = {Frontiers in Computer Science},
  pages = {1966725},
  title = {Cryptographically Verifiable Authorization for Autonomous {AI} Agents: A Falsifiable Hypothesis and Proof of Concept},
  volume = {8},
  year = {2026}
}

@misc{muruaga2026bounded,
  author = {Muruaga, Xabier},
  howpublished = {arXiv:2608.15888},
  title = {Bounded Agents: Delegation Security for Multi-Agent {AI} Systems},
  year = {2026}
}

@misc{zhao2026clawguard,
  author = {Zhao, Wei and Li, Zhe and Zhang, Peixin and Sun, Jun},
  howpublished = {arXiv:2604.11790},
  title = {{ClawGuard}: A Runtime Security Framework for Tool-Augmented {LLM} Agents Against Indirect Prompt Injection},
  year = {2026}
}

@misc{tallam2026propagation,
  author = {Tallam, Krti},
  howpublished = {arXiv:2605.05440},
  title = {Authorization Propagation in Multi-Agent {AI} Systems: Identity Governance as Infrastructure},
  year = {2026}
}

@misc{zhu2026revocation,
  author = {Zhu, Genliang and Wang, Chu},
  howpublished = {arXiv:2609.21284},
  title = {Authorization Revocation for Long-Running {AI} Agents: Root-Scoped Quiescence under Delegation and Asynchronous Execution},
  year = {2026}
}

@misc{zhu2026acquire,
  author = {Zhu, Genliang and Wang, Chu},
  howpublished = {arXiv:2609.14744},
  title = {Runtime Authorization for Resources Acquired by {AI} Agents},
  year = {2026}
}

@misc{lilienthal2025toctou,
  author = {Lilienthal, Derek and Hong, Sanghyun},
  howpublished = {arXiv:2508.17155},
  title = {Mind the Gap: Time-of-Check to Time-of-Use Vulnerabilities in {LLM}-Enabled Agents},
  year = {2025}
}

@misc{liu2026attesting,
  author = {Liu, Lifei and Yu, Haoran},
  howpublished = {arXiv:2608.30387},
  title = {Attesting Outputs and Delegation Ancestry in Multi-Agent {AI} Systems},
  year = {2026}
}

@misc{liu2026vera,
  author = {Liu, Lifei and Yu, Haoran and Jiang, Xiaochong},
  howpublished = {arXiv:2608.30091},
  title = {{VERA}: Authority-Preserving Edge Revocation for Federated {AI}-Agent Workflows},
  year = {2026}
}

@misc{zhou2026dynamic,
  author = {Zhou, Ziling},
  howpublished = {arXiv:2603.14332},
  title = {Governing Dynamic Capabilities: Cryptographic Binding and Reproducibility Verification for {AI} Agent Tool Use},
  year = {2026}
}

@misc{uchibeke2026before,
  author = {Uchibeke, Uchi},
  howpublished = {arXiv:2603.20953},
  title = {Before the Tool Call: Deterministic Pre-Action Authorization for Autonomous {AI} Agents},
  year = {2026}
}

@misc{santos2026commit,
  author = {Santos-Grueiro, Igor},
  howpublished = {arXiv:2607.10487},
  title = {Temporary Authority, Permanent Effects: Commit-Time Authorization for {LLM} Agents},
  year = {2026}
}

@misc{south2025authenticated,
  author = {South, Tobin and Marro, Samuele and Hardjono, Thomas and Mahari, Robert and Whitney, Cedric Deslandes and Greenwood, Dazza and Chan, Alan and Pentland, Alex},
  howpublished = {arXiv:2501.09674},
  title = {Authenticated Delegation and Authorized {AI} Agents},
  year = {2025}
}

@misc{shi2025progent,
  author = {Shi, Tianneng and He, Jingxuan and Wang, Zhun and Li, Hongwei and Wu, Linyu and Guo, Wenbo and Song, Dawn},
  howpublished = {arXiv:2504.11703},
  title = {Progent: Securing {AI} Agents with Privilege Control},
  year = {2025}
}

@inproceedings{debenedetti2026camel,
  author = {Debenedetti, Edoardo and Shumailov, Ilia and Fan, Tianqi and Hayes, Jamie and Carlini, Nicholas and Fabian, Daniel and Kern, Christoph and Shi, Chongyang and Terzis, Andreas and Tram{\`e}r, Florian},
  booktitle = {2026 IEEE Conference on Secure and Trustworthy Machine Learning (SaTML)},
  doi = {10.1109/SaTML68715.2026.00040},
  pages = {587--618},
  title = {Defeating Prompt Injections by Design},
  year = {2026}
}

@article{hou2026mcp,
  articleno = {302},
  author = {Hou, Xinyi and Zhao, Yanjie and Wang, Shenao and Wang, Haoyu},
  doi = {10.1145/3796519},
  journal = {ACM Transactions on Software Engineering and Methodology},
  number = {10},
  pages = {1--37},
  publisher = {Association for Computing Machinery},
  title = {{Model Context Protocol} ({MCP}): Landscape, Security Threats, and Future Research Directions},
  volume = {35},
  year = {2026}
}

@inproceedings{wu2025isolategpt,
  author = {Wu, Yuhao and Roesner, Franziska and Kohno, Tadayoshi and Zhang, Ning and Iqbal, Umar},
  booktitle = {Proceedings of the 2025 Network and Distributed System Security Symposium ({NDSS})},
  doi = {10.14722/ndss.2025.241131},
  publisher = {Internet Society},
  title = {{IsolateGPT}: An Execution Isolation Architecture for {LLM}-Based Agentic Systems},
  year = {2025}
}

@inproceedings{greshake2023injection,
  author = {Greshake, Kai and Abdelnabi, Sahar and Mishra, Shailesh and Endres, Christoph and Holz, Thorsten and Fritz, Mario},
  booktitle = {Proceedings of the 16th ACM Workshop on Artificial Intelligence and Security ({AISec})},
  doi = {10.1145/3605764.3623985},
  pages = {79--90},
  publisher = {ACM},
  title = {Not What You've Signed Up For: Compromising Real-World {LLM}-Integrated Applications with Indirect Prompt Injection},
  year = {2023}
}

@inproceedings{zhan2024injecagent,
  author = {Zhan, Qiusi and Liang, Zhixiang and Ying, Zifan and Kang, Daniel},
  booktitle = {Findings of the Association for Computational Linguistics: ACL 2024},
  doi = {10.18653/v1/2024.findings-acl.624},
  pages = {10471--10506},
  title = {{InjecAgent}: Benchmarking Indirect Prompt Injections in Tool-Integrated Large Language Model Agents},
  year = {2024}
}

@inproceedings{debenedetti2024agentdojo,
  author = {Debenedetti, Edoardo and Zhang, Jie and Balunovi{\'c}, Mislav and Beurer-Kellner, Luca and Fischer, Marc and Tram{\`e}r, Florian},
  booktitle = {Advances in Neural Information Processing Systems 37 ({NeurIPS}), Datasets and Benchmarks Track},
  doi = {10.52202/079017-2636},
  pages = {82895--82920},
  title = {{AgentDojo}: A Dynamic Environment to Evaluate Prompt Injection Attacks and Defenses for {LLM} Agents},
  year = {2024}
}

@article{hardy1988confused,
	author    = {Hardy, Norm},
	title     = {The Confused Deputy: (or Why Capabilities Might Have Been Invented)},
	journal   = {ACM SIGOPS Operating Systems Review},
	year      = {1988},
	month     = oct,
	volume    = {22},
	number    = {4},
	pages     = {36--38},
	publisher = {Association for Computing Machinery},
	doi       = {10.1145/54289.871709}
}

@article{dennis1966semantics,
  author = {Dennis, Jack B. and Van Horn, Earl C.},
  doi = {10.1145/365230.365252},
  journal = {Communications of the ACM},
  number = {3},
  pages = {143--155},
  title = {Programming Semantics for Multiprogrammed Computations},
  volume = {9},
  year = {1966}
}

@article{lampson1992authentication,
	author    = {Lampson, Butler and Abadi, Mart{\'i}n and Burrows, Michael and Wobber, Edward},
	title     = {{Authentication in Distributed Systems: Theory and Practice}},
	journal   = {ACM Transactions on Computer Systems},
	year      = {1992},
	month     = nov,
	volume    = {10},
	number    = {4},
	pages     = {265--310},
	publisher = {Association for Computing Machinery},
	doi       = {10.1145/138873.138874}
}

@inproceedings{birgisson2014macaroons,
	author    = {Birgisson, Arnar and Politz, Joe Gibbs and Erlingsson, {\'U}lfar and Taly, Ankur and Vrable, Michael and Lentczner, Mark},
	title     = {Macaroons: Cookies with Contextual Caveats for Decentralized Authorization in the Cloud},
	booktitle = {Proceedings of the 21st Annual Network and Distributed System Security Symposium ({NDSS})},
	publisher = {Internet Society},
	year      = {2014},
	doi       = {10.14722/ndss.2014.23212}
}

@misc{rfc2693,
	author       = {Ellison, Carl M. and Frantz, Bill and Lampson, Butler and Rivest, Ron and Thomas, Brian and Ylonen, Tatu},
	title        = {{SPKI Certificate Theory}},
	series       = {Request for Comments},
	number       = {2693},
	howpublished = {RFC 2693},
	publisher    = {RFC Editor},
	year         = {1999},
	month        = sep,
	doi          = {10.17487/RFC2693},
	url          = {https://www.rfc-editor.org/info/rfc2693/}
}

@article{sandhu1996rbac,
  author = {Sandhu, Ravi S. and Coyne, Edward J. and Feinstein, Hal L. and Youman, Charles E.},
  doi = {10.1109/2.485845},
  journal = {Computer},
  number = {2},
  pages = {38--47},
  title = {Role-Based Access Control Models},
  volume = {29},
  year = {1996}
}

@techreport{rfc9449,
  author = {Fett, Daniel and Campbell, Brian and Bradley, John and Lodderstedt, Torsten and Jones, Michael and Waite, David},
  doi = {10.17487/RFC9449},
  institution = {Internet Engineering Task Force},
  number = {9449},
  title = {{OAuth} 2.0 Demonstrating Proof of Possession ({DPoP})},
  type = {RFC},
  year = {2023}
}

@article{bernstein2012ed25519,
  author = {Bernstein, Daniel J. and Duif, Niels and Lange, Tanja and Schwabe, Peter and Yang, Bo-Yin},
  doi = {10.1007/s13389-012-0027-1},
  journal = {Journal of Cryptographic Engineering},
  number = {2},
  pages = {77--89},
  title = {High-Speed High-Security Signatures},
  volume = {2},
  year = {2012}
}

@techreport{rfc8032,
  author = {Josefsson, Simon and Liusvaara, Ilari},
  doi = {10.17487/RFC8032},
  institution = {Internet Research Task Force},
  month = {January},
  number = {8032},
  publisher = {RFC Editor},
  title = {Edwards-Curve Digital Signature Algorithm ({EdDSA})},
  type = {RFC},
  year = {2017}
}

@techreport{rfc8785,
  author = {Rundgren, Anders and Jordan, Bret and Erdtman, Samuel},
  doi = {10.17487/RFC8785},
  institution = {Internet Engineering Task Force},
  number = {8785},
  title = {{JSON} Canonicalization Scheme ({JCS})},
  type = {RFC},
  year = {2020}
}

@article{gmr1988,
  author = {Goldwasser, Shafi and Micali, Silvio and Rivest, Ronald L.},
  doi = {10.1137/0217017},
  journal = {SIAM Journal on Computing},
  number = {2},
  pages = {281--308},
  title = {A Digital Signature Scheme Secure Against Adaptive Chosen-Message Attacks},
  volume = {17},
  year = {1988}
}

@article{schneier1999audit,
  author = {Schneier, Bruce and Kelsey, John},
  doi = {10.1145/317087.317089},
  journal = {ACM Transactions on Information and System Security},
  number = {2},
  pages = {159--176},
  title = {Secure Audit Logs to Support Computer Forensics},
  volume = {2},
  year = {1999}
}

@inproceedings{crosby2009tamper,
	author    = {Crosby, Scott A. and Wallach, Dan S.},
	title     = {Efficient Data Structures for {Tamper-Evident} Logging},
	booktitle = {18th USENIX Security Symposium ({USENIX} Security 09)},
	year      = {2009},
	month     = aug,
	pages     = {317--334},
	address   = {Montreal, Quebec, Canada},
	publisher = {USENIX Association},
	url       = {https://www.usenix.org/conference/usenixsecurity09/technical-sessions/presentation/efficient-data-structures-tamper-evident}
}

@misc{rfc6962,
	author       = {Laurie, Ben and Langley, Adam and Kasper, Emilia},
	title        = {Certificate Transparency},
	series       = {Request for Comments},
	number       = {6962},
	howpublished = {RFC 6962},
	publisher    = {RFC Editor},
	year         = {2013},
	month        = jun,
	doi          = {10.17487/RFC6962},
	url          = {https://www.rfc-editor.org/info/rfc6962/}
}

@techreport{rfc9396,
  author = {Lodderstedt, Torsten and Richer, Justin and Campbell, Brian},
  doi = {10.17487/RFC9396},
  institution = {Internet Engineering Task Force},
  number = {9396},
  title = {{OAuth} 2.0 Rich Authorization Requests},
  type = {RFC},
  year = {2023}
}

@misc{rfc8693,
	author       = {Jones, Michael B. and Nadalin, Anthony and Campbell, Brian and Bradley, John and Mortimore, Chuck},
	title        = {{OAuth} 2.0 Token Exchange},
	series       = {Request for Comments},
	number       = {8693},
	howpublished = {RFC 8693},
	publisher    = {RFC Editor},
	year         = {2020},
	month        = jan,
	doi          = {10.17487/RFC8693},
	url          = {https://www.rfc-editor.org/info/rfc8693/}
}

@techreport{txntokens,
	author      = {Tulshibagwale, Atul and Fletcher, George and Kasselman, Pieter},
	title       = {Transaction Tokens},
	type        = {Internet-Draft},
	number      = {draft-ietf-oauth-transaction-tokens-11},
	institution = {Internet Engineering Task Force},
	publisher   = {Internet Engineering Task Force},
	year        = {2026},
	month       = jul,
	day         = {30},
	url         = {https://datatracker.ietf.org/doc/draft-ietf-oauth-transaction-tokens/11/}
}

@misc{rfc9421,
	author       = {Backman, Annabelle and Richer, Justin and Sporny, Manu},
	title        = {{HTTP} Message Signatures},
	series       = {Request for Comments},
	number       = {9421},
	howpublished = {RFC 9421},
	publisher    = {RFC Editor},
	year         = {2024},
	month        = feb,
	doi          = {10.17487/RFC9421},
	url          = {https://www.rfc-editor.org/info/rfc9421/}
}

@techreport{rfc3986,
  author = {Berners-Lee, Tim and Fielding, Roy T. and Masinter, Larry},
  doi = {10.17487/RFC3986},
  institution = {Internet Engineering Task Force},
  number = {3986},
  title = {Uniform Resource Identifier ({URI}): Generic Syntax},
  type = {RFC},
  year = {2005}
}

@misc{rfc9110,
	author       = {Fielding, Roy T. and Nottingham, Mark and Reschke, Julian},
	title        = {{HTTP} Semantics},
	series       = {Request for Comments},
	number       = {9110},
	howpublished = {RFC 9110},
	publisher    = {RFC Editor},
	year         = {2022},
	month        = jun,
	doi          = {10.17487/RFC9110},
	url          = {https://www.rfc-editor.org/info/rfc9110/}
}

@misc{ucan,
	author = {Gozalishvili, Irakli and Holmgren, Daniel and Kr{\"u}ger, Philipp and Zelenka, Brooklyn},
	editor = {Zelenka, Brooklyn},
	title  = {{User Controlled Authorization Network} ({UCAN}) Specification},
	note   = {Version 1.0.0; accessed 29 October 2026},
	url    = {https://github.com/ucan-wg/spec}
}

@misc{ucaninvocation,
	author = {Zelenka, Brooklyn and Gozalishvili, Irakli and Lakhani, Zeeshan and Dias, Hugo},
	editor = {Zelenka, Brooklyn and Gozalishvili, Irakli},
	title  = {{UCAN} Invocation Specification},
	note   = {Version 1.0.0; accessed 29 October 2026},
	url    = {https://github.com/ucan-wg/invocation}
}

@misc{biscuit,
	author = {{Eclipse Biscuit}},
	title  = {Biscuit, a bearer token with offline attenuation and decentralized verification},
	note   = {Stable specification; accessed 29 October 2026},
	url    = {https://doc.biscuitsec.org/reference/specifications}
}

@misc{psd2rts,
	author       = {{European Commission}},
	title        = {{Commission Delegated Regulation (EU) 2018/389 of 27 November 2017 supplementing Directive (EU) 2015/2366 of the European Parliament and of the Council with regard to regulatory technical standards for strong customer authentication and common and secure open standards of communication}},
	howpublished = {Official Journal of the European Union, L 69, 13 March 2018, pp. 23--43},
	year         = {2018},
	url          = {https://eur-lex.europa.eu/eli/reg_del/2018/389/oj}
}

@inproceedings{tsai2025conseca,
  author = {Tsai, Lillian and Bagdasarian, Eugene},
  booktitle = {Proceedings of the 2025 Workshop on Hot Topics in Operating Systems ({HotOS} '25)},
  doi = {10.1145/3713082.3730378},
  month = {May},
  pages = {8--17},
  publisher = {Association for Computing Machinery},
  title = {Contextual Agent Security: A Policy for Every Purpose},
  year = {2025}
}

@misc{costa2025fides,
  author = {Costa, Manuel and K{\"o}pf, Boris and Kolluri, Aashish and Paverd, Andrew and Russinovich, Mark and Salem, Ahmed and Tople, Shruti and Wutschitz, Lukas and Zanella-B{\'e}guelin, Santiago},
  howpublished = {arXiv:2505.23643},
  title = {Securing {AI} Agents with Information-Flow Control},
  year = {2025}
}

@inproceedings{zhu2025melon,
	author    = {Zhu, Kaijie and Yang, Xianjun and Wang, Jindong and Guo, Wenbo and Wang, William Yang},
	title     = {{MELON}: Provable Defense Against Indirect Prompt Injection Attacks in {AI} Agents},
	booktitle = {Proceedings of the 42nd International Conference on Machine Learning},
	editor    = {Singh, Aarti and Fazel, Maryam and Hsu, Daniel and Lacoste-Julien, Simon and Berkenkamp, Felix and Maharaj, Tegan and Wagstaff, Kiri and Zhu, Jerry},
	series    = {Proceedings of Machine Learning Research},
	volume    = {267},
	pages     = {80310--80329},
	publisher = {PMLR},
	year      = {2025},
	month     = jul,
	url       = {https://proceedings.mlr.press/v267/zhu25z.html}
}

@inproceedings{meier2013tamarin,
	author    = {Meier, Simon and Schmidt, Benedikt and Cremers, Cas and Basin, David},
	title     = {The {TAMARIN} Prover for the Symbolic Analysis of Security Protocols},
	booktitle = {Computer Aided Verification},
	editor    = {Sharygina, Natasha and Veith, Helmut},
	series    = {Lecture Notes in Computer Science},
	volume    = {8044},
	pages     = {696--701},
	publisher = {Springer},
	year      = {2013},
	doi       = {10.1007/978-3-642-39799-8_48}
}

\appendix

\section{Proof of Lemma~\ref{lem:enc}}
\label{app:enc}

$\Enc$ maps $\mathcal{D}$ to byte strings by the JCS productions~\cite{rfc8785}. \texttt{null}, \texttt{true} and \texttt{false} map to their literals. An integer maps to its shortest decimal form, with a leading \texttt{-} for negative values and no leading zeros. A string maps to \texttt{"} followed by its UTF-8 bytes, with \texttt{"}, \texttt{\textbackslash} and control characters replaced by fixed escape sequences, followed by \texttt{"}. An array maps to \texttt{[}, the encodings of its elements separated by \texttt{,}, and \texttt{]}. An object maps to \texttt{\{}, its members $\Enc(k)\,\texttt{:}\,\Enc(v)$ in increasing key order separated by \texttt{,}, and \texttt{\}}.

We show by strong induction on $|\Enc(x)|$ that $\Enc(x)$ determines $x$, and that $\Enc(x)$ is self-delimiting: a parser that reads a value from $\Enc(x)$ followed by one of \texttt{,}, \texttt{]}, \texttt{\}} or \texttt{:} stops exactly at the end of $\Enc(x)$. The first byte fixes the production: \texttt{n}, \texttt{t} or \texttt{f} a literal, \texttt{-} or a digit an integer, \texttt{"} a string, \texttt{[} an array, \texttt{\{} an object. A literal is fixed by its bytes. An integer's digits end at the first byte that is not a digit, and shortest decimal forms are in bijection with the integers. In a string, every \texttt{"} and \texttt{\textbackslash} inside is escaped, so the first unescaped \texttt{"} ends it, and the escape map is injective on scalar values. For an array or object, the induction hypothesis parses the first element or member uniquely and determines where it ends. The following byte is either a separator or the closing bracket, and the same argument continues. Keys are distinct and sorted, so the member sequence determines the object. Hence $\Enc(x)=\Enc(x')$ implies $x=x'$. Injectivity does not depend on the key alphabet. Restricting keys to $[\mathtt{a}\text{-}\mathtt{z}\,\mathtt{0}\text{-}\mathtt{9}\,\_]$ makes the JCS order by UTF-16 code units coincide with byte order, so an implementation that sorts keys by bytes still produces the JCS encoding. \qed

\section{Proof of Lemma~\ref{lem:scope}}
\label{app:scope}

Let $a\models\theta_c\in S_c$ and $\theta_c\sqsubseteq\theta_p$. Tool, operation and argument names carry over. If $\rho_p$ is exact then $\rho_c=\rho_p$ and $r=\rho_p$. If $\rho_p=w/*$ and $\rho_c$ is exact, then $r=\rho_c$ is $w$ followed by at least one segment. If $\rho_c=w'/*$, then $r$ is $w'$ followed by at least one segment and $w'$ equals $w$ or extends it by whole segments, so $r$ is $w$ followed by at least one segment. For each argument $k$ with $\kappa_p(k)\neq\star$, $a.\mathit{args}[k]\in\kappa_c(k)\subseteq\kappa_p(k)$. Hence $a\models\theta_p$.
\qed

\section{Proof of Theorem~\ref{thm:main}}
\label{app:thm}

Define three events over the whole run. $F_{\mathit{AS}}$: some \tagm{permit} message that the $\mathit{AS}$ did not sign verifies under $pk_{\mathit{AS}}$. $F$: some message that the oracles did not sign for key $i$ verifies under the key of an uncorrupted root or agent $i$. $\mathit{Coll}$: the run hashes two distinct tagged inputs to the same digest. We show $W_1\subseteq F_{\mathit{AS}}\cup\mathit{Coll}$, $W_3\cup W_4\subseteq F$, $W_6\subseteq F\cup\mathit{Coll}$, and $\Pr[W_2]=\Pr[W_5]=0$. Then $\Pr[\mathcal{A}\text{ wins}]\le\Pr[F_{\mathit{AS}}]+\Pr[F]+\Pr[\mathit{Coll}]$. $\mathcal{B}_1$ runs the game with its challenge key as $pk_{\mathit{AS}}$ and answers $\mathsf{Approve}$ with its signing oracle, so $\Pr[F_{\mathit{AS}}]\le\mathrm{Adv}(\mathcal{B}_1)$. $\mathcal{B}_2$ embeds its challenge key at a uniformly chosen root or agent index, answers $\mathsf{Root}$ and $\mathsf{Sign}$ queries for it with its oracle and aborts if that index is corrupted. The index is independent of $\mathcal{A}$'s view, so $\Pr[F]\le N\cdot\mathrm{Adv}(\mathcal{B}_2)$. Because $F$ is one event, (W3), (W4) and (W6) share this single factor $N$. $\mathcal{B}_3$ runs the game with all keys and outputs any colliding pair from the run, so $\Pr[\mathit{Coll}]\le\mathrm{Adv}(\mathcal{B}_3)$. By (T1), the gateway executes a call only after lines~1--12 have passed.
\emph{(W1)} Line~1 accepted $\sigma_{P^*}$ under $pk_{\mathit{AS}}$. By (T4), every \tagm{permit} message the $\mathit{AS}$ signs is a permit recorded in $L_{\mathit{AS}}$. If $b_{P^*}$ is not among them, $F_{\mathit{AS}}$ holds. Otherwise $(P^*,a)\in L_{\mathit{AS}}$ for the call $a$ whose digest $b_{P^*}.c$ the $\mathit{AS}$ computed, and line~6 gives $\Hash{call}(a^*)=\Hash{call}(a)$ with $a^*\neq a$. Lemma~\ref{lem:enc} makes the two inputs distinct, so $\mathit{Coll}$ holds.
\emph{(W2)} Both executions passed line~12 with the same nonce. Insert-if-absent is linearizable (T1), so the later one found the nonce and was denied. Two distinct permits that share a nonce cause a denial, not a second execution.
\emph{(W3)} Line~2 accepted $\sigma_h$ on a \tagm{req} message that the uncorrupted holder never signed, which is $F$.
\emph{(W4)} Line~3 checked (C1)--(C2), so $\sigma_1^*$ verifies under the key of $\mathit{iss}_1^*\in\mathcal{R}$. Roots are never corrupted (T3), so $D_1^*\notin L_R$ implies $F$. Otherwise $D_1^*$ is an honest root delegation. Later links may be signed by corrupted agents, but line~3 checked (C4) for every link, so Lemma~\ref{lem:scope} gives $\sem{S_n^*}\subseteq\sem{S_1^*}$, and line~5 gives $a^*\in\sem{S_n^*}$, a contradiction.
\emph{(W5)} Lines~8--11 read the clock, the active set, the epoch and the resource version at the commit point. $\mathsf{SetPolicy}$ needs $\Lambda_\pi$ exclusively, $\mathsf{Revoke}(u,\tau)$ needs $\Lambda_{u,\tau}$, and every writer of a guarded resource takes $\Lambda_r$ or is excluded by the tool's conditional execution (T2). All of these are held by the execution, so each value read is the current one at the commit point, and a stale value causes a denial.
\emph{(W6)} Line~3 checked (C1) and (C3), so $\sigma_k^*$ verifies under the key of $\mathit{iss}_k^*$ and $\Hash{obj}(D_{k-1}^*)=b_k^*.\eta_{k-1}$. If $b_k^*$ was never signed for $\mathit{iss}_k^*$, $F$ holds. Otherwise $L_{\mathit{iss}_k^*}$ records $(b_k^*,D)$ with $D\neq D_{k-1}^*$ and $\Hash{obj}(D)=b_k^*.\eta_{k-1}$, and Lemma~\ref{lem:enc} gives $\mathit{Coll}$.
\qed

\paragraph{Audit soundness (informal).} Suppose the verifier accepts $(R_i,P,a,C,y)$. Under (T1) and (T3)--(T5), the same reductions plus one reduction $\mathcal{B}_G$ against the gateway key support the following claim, which we argue without a full proof. Except with probability $\mathrm{Adv}^{\mathrm{euf}}_{\mathrm{Ed25519}}(\mathcal{B}_G)$ plus the bound of Theorem~\ref{thm:main}, $G$ admitted exactly $a$ under a permit that the $\mathit{AS}$ issued for $a$, the permit traces to an authentic root delegation with $a\in\sem{S_1}$, and $y$ and $\mathit{st}$ are what $G$ recorded. Over a log, hash links and consecutive indices expose deletion, insertion and reordering of interior receipts. They do not expose removal of a suffix.

\section{Symbolic Model}
\label{app:tamarin}

The Tamarin model (about 310 lines) has rules for root delegation, agent delegation, approval requests, permit issuance, gateway admission and revocation. Signatures and hashes are the built-in \texttt{signing} and \texttt{hashing} theories. The adversary controls the network, can reveal any agent key and, in a second variant, the $\mathit{AS}$ key. The nonce set is modeled by a uniqueness restriction on the admission action, the epoch by a linear state fact that $\mathsf{Revoke}$ replaces, and containment (C4) by a restriction over a public relation that holds exactly for the scope pairs the syntactic check accepts. Lemma~\ref{lem:scope} carries it to denotations. Tamarin~1.10.0 proved the following lemmas automatically for an unbounded number of sessions in 3\,min\,41\,s on the laptop of App.~\ref{app:perf}. L1~(executability): an honest run admits a call. L2~(execution binding): every admitted call has a matching permit event, unless the $\mathit{AS}$ key was revealed. L3~(single use): no permit is admitted twice. L4~(holder binding): every admission with an unrevealed holder key follows a request event by that holder for that call and permit. L5~(chain integrity): every link issued by an unrevealed agent key appears after the parent it was issued under. L6~(root origin): every admitted chain starts with a root delegation event. L7~(fence): no admission uses an epoch older than a completed revocation of its task. L8~(containment under $\mathit{AS}$ compromise): L6 and the containment relation hold with the $\mathit{AS}$ key revealed. With the digest comparison removed from the admission rule, Tamarin falsified L2 and returned the substitution trace of Fig.~\ref{fig:aesa}. The model does not cover expiry, state preconditions or the concrete scope algebra, which the computational proof and Lemma~\ref{lem:scope} address.

\section{Security Property Map}
\label{app:propmap}

Table~\ref{tab:propmap} maps each security property of Sect.~\ref{sec:analysis} to the gateway check that enforces it, its formal statement, the trust assumptions it needs and the experimental evidence of Sect.~\ref{sec:eval}.

\begin{table}[H]
\centering
\caption{Security properties of EBDP. ``Line'' refers to Algorithm~\ref{alg:gateway}. ``Assumes'' lists trust assumptions of Sect.~\ref{sec:threat}, and ``Cases'' lists attack families of Table~\ref{tab:security}. ``Evidence'' reports the tested outcome, including the cases that the variant without that check admitted. The formal column holds for every adversary in the model up to the bound of Theorem~\ref{thm:main}, and the evidence column only for the tested cases.}
\label{tab:propmap}
\setlength{\tabcolsep}{2pt}
\scriptsize
\begin{tabular}{@{}L{1.7cm}L{1.75cm}L{1.15cm}L{1.05cm}L{1.55cm}L{3.8cm}@{}}
\toprule
Property & Enforcing check & Formal & Assumes & Cases & Evidence \\
\midrule
Execution binding & line 6, call digest & (W1), Cor.~\ref{cor:intended} & T1, T4, T5 (T6 for Cor.~\ref{cor:intended}) & A1--A3, A12, A15 & rejects A1--A3 (automatic) and A15-c (confirmed), bind ablation admits A1--A3, A15-c \\
Permit authenticity & line 1 & (W1) & T1, T4, T5 & A18 & sig ablation admits A18 \\
Single use & line 12 & (W2) & T1 & A6 & rejects A6, nonce ablation admits A6, one execution in each of 200 racing rounds \\
Holder binding & line 2 & (W3) & T1, T5 & A7, A12 & holder ablation admits A7 \\
Scope containment & lines 3--5, (C1)--(C6), $\Canon$ & (W4), Prop.~\ref{prop:ascomp} & T1--T3, T5 & A4, A5, A11, A13, A14a--c, A16 & chain ablation admits A14a--c, canon ablation admits A16 \\
Chain integrity & line 3, (C3) & (W6) & T1, T3, T5 & unit tests & spliced chains rejected, Tamarin lemma L5 \\
Expiry & line 8 & (W5) & T1 & A17 & expiry ablation admits A17 \\
Revocation fence & lines 4, 10 under $\Lambda_{u,\tau}$ & (W5) & T1 & A10 & 0 of 9{,}048 post-fence queued calls ran, epoch ablation admits A10 \\
Policy version & line 9 & (W5) & T1 & A8 & policy ablation admits A8 \\
State precondition & line 11 & (W5) & T1, T2 & A9 & state ablation admits A9 \\
Receipt integrity & gateway signature, hash links & audit soundness (informal) & T1, T5 & RQ4 & 5 manipulations, each detected in 100/100 trials \\
Log completeness & none & not provided & n/a & RQ4 & suffix truncation detected in 0/100 trials \\
\bottomrule
\end{tabular}
\end{table}
\clearpage

\section{Latency and Message Size}
\label{app:perf}

\paragraph{Platform.} Timing experiments ran on a laptop with an AMD Ryzen~5 5600H (6 cores) under Windows~11 with a fixed high-performance power plan, CPython~3.10.11. Each latency is the per-run median of 1{,}000 samples after 50 warm-up samples, with systems interleaved in round-robin order. We report the mean over five independent runs with a 95\% $t$-interval.

Table~\ref{tab:perf} gives the latencies and sizes summarized in Sect.~\ref{sec:eval-perf}. We report per-link increments but fitted no regression model. One Ed25519 verification took 121\,$\mu$s, one signature 49\,$\mu$s and one call digest 9\,$\mu$s. EBDP's overhead over B3 is one extra verification (the permit), one receipt signature, the permit and receipt digests and the state-store operations, none of which depends on depth. Chain verification adds 136\,$\mu$s per link (the mean increment between depths 1 and 20): one verification plus the encoding, hashing and containment check of the link. Permit issuance at the $\mathit{AS}$ costs slightly more than B4 admission. It costs less than EBDP admission, because EBDP admission adds a second verification and the receipt. B0 and B2 admitted in 0.14 and 0.15\,ms regardless of depth, because they verify one signature.

\begin{table}[h]
\centering
\caption{Latency in ms (mean of five per-run medians $\pm$ 95\% CI half-width) and encoded size in bytes, against delegation depth $n$. Admission includes the tool call and receipt signing.}
\label{tab:perf}
\setlength{\tabcolsep}{3.5pt}
\footnotesize
\begin{tabular}{@{}lrrrrr@{}}
\toprule
Depth $n$ & 1 & 2 & 5 & 10 & 20 \\
\midrule
EBDP admission & 0.60 $\pm$ 0.01 & 0.76 $\pm$ 0.01 & 1.17 $\pm$ 0.02 & 1.89 $\pm$ 0.03 & 3.28 $\pm$ 0.05 \\
B4 admission & 0.35 $\pm$ 0.01 & 0.49 $\pm$ 0.01 & 0.92 $\pm$ 0.02 & 1.62 $\pm$ 0.03 & 3.02 $\pm$ 0.05 \\
B3 admission & 0.32 $\pm$ 0.01 & 0.46 $\pm$ 0.01 & 0.88 $\pm$ 0.02 & 1.58 $\pm$ 0.03 & 2.98 $\pm$ 0.04 \\
EBDP $-$ B3 & 0.28 & 0.30 & 0.29 & 0.31 & 0.30 \\
Permit issuance & 0.37 $\pm$ 0.01 & 0.51 $\pm$ 0.01 & 0.93 $\pm$ 0.02 & 1.63 $\pm$ 0.03 & 3.03 $\pm$ 0.05 \\
Receipt verification & 0.43 $\pm$ 0.01 & 0.57 $\pm$ 0.01 & 0.98 $\pm$ 0.02 & 1.69 $\pm$ 0.03 & 3.07 $\pm$ 0.05 \\
Chain verification & 0.16 $\pm$ 0.01 & 0.29 $\pm$ 0.01 & 0.70 $\pm$ 0.01 & 1.38 $\pm$ 0.02 & 2.74 $\pm$ 0.04 \\
\midrule
Chain size & 416 & 896 & 2{,}336 & 4{,}737 & 9{,}557 \\
Request size & 1{,}145 & 1{,}625 & 3{,}065 & 5{,}467 & 10{,}287 \\
\bottomrule
\end{tabular}
\end{table}

\paragraph{Size and repeated verification.} The permit (449 to 450 bytes) and the receipt (634 bytes) do not grow with depth. The chain adds about 480 bytes per hop in our JSON encoding with hex signatures. Chain verification runs twice per call, at the $\mathit{AS}$ and at the gateway, and Proposition~\ref{prop:ascomp} relies on the gateway's check. Caching verified chain prefixes would remove most of this cost for repeated calls on one chain. We did not evaluate caching.

\section{Scope Size}
\label{app:scopesize}

To measure containment with larger scopes, we gave the root $|S_1|\in\{1,4,16,64\}$ templates over eight tool operations and let every hop keep half of its parent's templates (at least one) and narrow one value set, at depth~5. The four containment checks at the gateway took 0.01, 0.04, 0.15 and 0.58\,ms in total, and admission took 1.17, 1.22, 1.39 and 1.98\,ms. At 64 root templates, containment and the larger chain encoding together add 0.81\,ms, about as much as six extra hops.
Indexing templates by tool and operation limits each check to comparing every child template with the parent templates of the same tool and operation, so its cost grows with the product of those two counts.

\section{Fuzzing Operators}
\label{app:fuzz}

The 1{,}000 seed requests of Sect.~\ref{sec:eval-fuzz} carried fresh permits across the three tools, and the eight mutation operators act on keys, whitespace, types, numbers, arguments, strings and resources (Table~\ref{tab:fuzz}). Every mutant carried a permit of its own, so single use did not mask a result. Against an earlier version of our encoder, which serialized Python objects directly without the strict front end, the 3{,}125 lone-surrogate mutants raised an unhandled \texttt{UnicodeEncodeError} instead of a denial. The strict front end closes this crash path.

\begin{table}[h]
\centering
\caption{Mutation operators of RQ2 and gateway outcomes, 12{,}500 mutants each. String mutations split evenly over their four kinds. ``Admitted, differs'' counts admitted mutants whose canonical form differs from the approved call.}
\label{tab:fuzz}
\setlength{\tabcolsep}{3pt}
\footnotesize
\begin{tabular}{@{}lrrr@{}}
\toprule
Operator & Admitted & Denied & Admitted, differs \\
\midrule
Key reordering & 12{,}500 & 0 & 0 \\
Inter-token whitespace & 12{,}500 & 0 & 0 \\
Duplicate key with another value & 0 & 12{,}500 & 0 \\
Type change (integer, string, Boolean, null) & 0 & 12{,}500 & 0 \\
Integer $\ge 2^{53}$ or floating-point number & 0 & 12{,}500 & 0 \\
Added or removed argument & 0 & 12{,}500 & 0 \\
String mutation (NFD, confusable, lone surrogate, case) & 0 & 12{,}500 & 0 \\
Resource mutation (dot segment, \texttt{\%2e}/\texttt{\%2f}, \texttt{//}, trailing \texttt{/}) & 0 & 12{,}500 & 0 \\
\midrule
Total & 25{,}000 & 75{,}000 & 0 \\
\bottomrule
\end{tabular}
\end{table}

\section{Throughput under Tool Latency}
\label{app:tput}

\begin{table}[h]
\centering
\caption{Admission throughput (requests/s, mean of five repetitions without dispersion, depth~3, 2{,}000 requests, 64 worker threads over 64 tasks) against injected tool latency.}
\label{tab:tput}
\setlength{\tabcolsep}{6pt}
\footnotesize
\begin{tabular}{@{}lrrrr@{}}
\toprule
Tool latency & 0\,ms & 1\,ms & 10\,ms & 100\,ms \\
\midrule
One global lock & 1{,}018 & 512 & 91.4 & 9.90 \\
Per-task locks (Sect.~\ref{sec:concurrency}) & 1{,}006 & 968 & 944 & 627 \\
\bottomrule
\end{tabular}
\end{table}

Table~\ref{tab:tput} injects a delay into every tool call. With one global lock, throughput follows $1/(\ell+0.95\,\text{ms})$ for tool latency $\ell\ge1$\,ms, where 0.95\,ms is the per-call time outside the tool implied by the measured rows, and falls to 9.90 requests/s at 100\,ms, so a global lock over external I/O caps throughput near the inverse of the tool latency. With per-task locks, tool waits of different tasks overlap. Throughput stayed between 944 and 1{,}006 requests/s up to 10\,ms and reached 627 requests/s at 100\,ms, close to the bound of 64 tasks divided by the call time. All figures come from one CPython process, where the global interpreter lock serializes the cryptography, so they describe this prototype and not the capacity of the design.

\section{Retries and Idempotency}
\label{app:retry}

A permit authorizes at most one attempt, so single use blocks transparent retries. The gateway passes the nonce to the tool as an idempotency key (line~14 of Algorithm~\ref{alg:gateway}). A re-approved call gets a new nonce, so a deduplicating tool cannot recognize the retry of an unknown-outcome call unless the $\mathit{AS}$ or the tool links the two permits, which EBDP does not specify.

\section{Replay Races and Failures}
\label{app:conc}

This appendix gives the full setup of four experiments summarized in Sect.~\ref{sec:eval-conc}.

\paragraph{Revocation under queued execution.} Three sibling agents each held a depth-1 chain from the same root and task, and all requests went through one gateway. We queued 300 approved requests per agent, shuffled them, and drained the queue with eight worker threads. At a random point between 25\% and 75\% of the drain, the root called $\mathsf{Revoke}$. We read the number of executions already committed under $\Lambda_{u,\tau}$ inside the revocation, so the before/after split is exact.

\paragraph{Replay races.} For $k\in\{1,10,50,100,500\}$ threads we ran 50 rounds. In each round, all $k$ threads submitted the same valid request simultaneously behind a barrier. Across all 250 rounds and 33{,}050 submissions, exactly one submission executed per round. The 50 rounds with $k=1$ cannot race, so the evidence comes from the other 200. All threads shared one gateway process and one nonce store. Under the global interpreter lock the threads interleave rather than run in parallel, so this experiment tests the atomicity of insert-if-absent in our store, not parallel hardware. Several gateway instances sharing a permit remain untested.

\paragraph{Evidence tampering.} We generated a log of 1{,}000 receipts and ran 100 trials of six manipulations at random positions. The verifier detected all 100 trials of each of five: rewriting the executed call in the application's own log, altering a receipt field, re-signing a receipt with an attacker key, deleting an interior receipt, and swapping two receipts. It detected none of the 100 suffix truncations.

\paragraph{Failures.} We submitted 1{,}000 approved calls to tools configured to raise an exception on 10\% of the calls and to time out on 5\%. The gateway returned 850 $\mathsf{ok}$, 100 $\mathsf{failed}$ and 50 $\mathsf{unknown}$ outcomes, each with a signed receipt, and denied all 150 resubmissions of a failed or unknown call under its original permit. In 200 crash trials we killed the gateway process at a uniformly random instant during a stream of admissions and restarted it. In all 200 trials, every tool effect on disk had a receipt after recovery. In 61 trials the crash fell between a tool effect and its receipt, and recovery signed an $\mathsf{unknown}$ receipt for it.

\end{document}